\documentclass[lettersize,journal]{IEEEtran}

\usepackage{amssymb,amsfonts}
\usepackage{amsthm}     
\usepackage{cite}       
\usepackage{xcolor}     
\usepackage{array}
\usepackage[caption=false,font=normalsize,labelfont=sf,textfont=sf]{subfig}
\usepackage{textcomp}
\usepackage{stfloats}
\usepackage{url}
\usepackage{verbatim}
\usepackage{graphicx}
\usepackage{bm}
\usepackage{booktabs}
\usepackage{multirow}   
\usepackage{makecell}
\usepackage{dsfont}
\usepackage{empheq} 
\usepackage[most]{tcolorbox}
\newtcolorbox{empheqboxed}{colback=white, 
    colframe=black,
    boxrule=0.25mm,
    width=\columnwidth,
    sharpish corners,
    top=-2mm, 
    left=2pt,
    bottom=5pt
}

\usepackage[autostyle]{csquotes}

\usepackage{mathtools}
\usepackage{enumitem}

\newcommand{\Let}{\coloneqq}
\newcommand{\teL}{\eqqcolon}

\newcommand{\pdmat}[1]{\mathbb{S}_{++}^{#1}}
\newcommand{\psdmat}[1]{\mathbb{S}_{+}^{#1}}
\newcommand{\Nz}{\ensuremath{\mathbb{N}}}
\newcommand{\norm}[1]{\ensuremath{\left\lVert #1 \right\rVert}}
\newcommand{\socx}{\ensuremath{\texttt{socx}}}
\newcommand{\eps}{\ensuremath{\varepsilon}}
\newcommand{\amocs}{\ensuremath{\texttt{AMOCS}}}
\newcommand{\sdp}{\ensuremath{\texttt{SDP}}}
\DeclarePairedDelimiterX\aset[1]\lbrace\rbrace{#1}

\renewcommand{\Re}{\mathbb{R}}
\newcommand{\tr}{\ensuremath{\operatorname{tr}}}

\AtBeginDocument{\renewcommand{\t}{^{\mbox{\tiny\sffamily\upshape T}}}}

\newcommand{\half}{1/2}

\newcommand{\psd}[1]{\mathbb{S}_{+}^{#1}}
\newcommand{\pd}[1]{\mathbb{S}_{++}^{#1}}

\newtheorem{theorem}{Theorem}
\newtheorem{lemma}[theorem]{Lemma}

\newtheorem{proposition}[theorem]{Proposition}

\theoremstyle{definition}

\theoremstyle{remark}
\newtheorem{remark}[theorem]{Remark}

\def\BibTeX{{\rm B\kern-.05em{\sc i\kern-.025em b}\kern-.08em
    T\kern-.1667em\lower.7ex\hbox{E}\kern-.125emX}}
\usepackage{balance}

\usepackage[hidelinks]{hyperref}

\begin{document}

\title{\(\amocs\): Amortized Optimization for Fast Covariance Steering}
\author{Dimitrios Moustroufis$^{1}$, Siddhartha Ganguly$^{2}$, Panagiotis Tsiotras$^{3}$
\thanks{$^{1}$ Ph.D. student, School of Aerospace Engineering, Georgia Institute of Technology, Atlanta, GA, 30332, USA. Email:
 {\tt\small dimoustroufis@gatech.edu}}%
 \thanks{$^{2}$ Assistant Professor, Indian Institute of Technology, Kharagpur, WB, 721302 India. Email:
 {\tt\small siddhartha@ai.iitkgp.ac.in}}%
\thanks{$^{3}$ David and Andrew Lewis Chair and Professor, School of Aerospace Engineering, and Institute for Robotics and Intelligent Machines, Georgia Institute of Technology, Atlanta, GA, 30332, USA. Email:
 {\tt\small tsiotras@gatech.edu}}%
}


\maketitle

\begin{abstract}
    This article, employing tools from amortized optimization, establishes a new framework that enables fast solution of discrete-time covariance steering problems under chance constraints.
    We exploit a neural network to learn the solution of a class of covariance steering problems, which are typically solved as semi-definite programs (SDPs), and provide hard guarantees for the terminal and chance constraints.
    Therefore, the cost of solving an SDP is effectively replaced by the substantially smaller cost of a single inference.
    We develop a closed-form, differentiable algorithm that modifies the feedback gains predicted by the neural network to guarantee satisfaction of the terminal covariance constraint.
    Moreover, we enforce the terminal mean constraints as well as the chance constraints through a convex quadratic program, which is implemented as a differentiable convex optimization layer.
    Compared against state-of-the art covariance steering algorithms, our framework offers orders of magnitude improvement in computation time, while incurring only minimal loss in terms of optimality.
    We demonstrate the proposed framework on examples of practical interest, namely path planning for quadrotor landing and spacecraft inspection maneuver control.    
\end{abstract}


\section{Introduction}
\IEEEPARstart{C}{ovariance} Control (CC) and Covariance Steering (CS) constitute computationally viable subclasses of stochastic optimal control problems that 
account for the stochasticity in the dynamics and initial conditions by using feedback to shape the state distribution.
Following common usage, we refer to the infinite-horizon problem as CC and the finite-horizon problem as CS.
The literature on CC precedes that on CS; the original works \cite{ref:CovSteer:I,ref:CovSteer:II} developed feedback laws that assign a prescribed steady-state covariance of a linear system.
The work \cite{chen2016optimal1} was the first to address the finite-time covariance steering problem, in continuous-time and without state or input constraints; it showed that, when the noise and the control enter through the same channels, the minimum-energy solution is available in closed form; the case of general noise channels was treated in \cite{chen2016optimal2}.
Subsequent works addressed the discrete-time problem subject to expectation-type input constraints \cite{bakolas_finite-horizon_2018} and chance constraints on the state \cite{okamoto_optimal_2018} via Semidefinite Program (SDP) formulations.
More recently, computationally efficient CS algorithms have been developed in~\cite{liu_optimal_2024, rapakoulias_discrete-time_2023, dokania_socx_2026}.

The ability of CS to guarantee constraint satisfaction with high probability, as well as to control the dispersion of the terminal state of a stochastic system, makes it well-suited to applications that require safety guarantees under uncertainty.
For instance, \cite{knaup_safe_2023} and \cite{yin2022mppi} combine CS with MPC and MPPI, respectively, for autonomous vehicle control, while \cite{pilipovsky2021optimalrisk} and \cite{rapakoulias_discrete-time_2023} apply CS to spacecraft rendezvous and docking and to quadrotor path planning, respectively.
A common thread in these applications is the need for a fast solution of the CS problem; the receding-horizon schemes of \cite{knaup_safe_2023,yin2022mppi} must re-solve the CS problem iteratively at every step, whereas \cite{pilipovsky2021optimalrisk,rapakoulias_discrete-time_2023} do not consider its on-line solution, which would enable re-planning as conditions change.
However, even the most efficient CS formulations in the current literature require the solution of SDPs whose size grows rapidly with the state dimension and the steering horizon.
This hinders the application of CS approaches to systems with real-time requirements, thus motivating the present work, which aims to obtain fast and scalable solutions to the CS problem using learning-based methods.

The use of learning-based techniques to expedite the solution of optimal control problems has been studied extensively, particularly in Model Predictive Control (MPC), where fast execution is paramount \cite{parisini1995regulator, hertneck2018mpc, zhang2021rapidmpc, drgona2022differentiable, ref:SG:DC:ExMPC:I,ref:SG:DC:ExMPC:II}.
Practical applications often require constraints on the state and control trajectories, such as keep-out zones, actuator limits, or sensor range limits.
In CS, in particular, Linear Matrix Inequality (LMI) constraints are imposed on the state covariance.
However, introducing a neural network approximator into the control law hinders the satisfaction of hard constraints.
Indeed, most of the aforementioned approaches do not enforce hard constraints on the output of the approximator \cite{parisini1995regulator, hertneck2018mpc, zhang2021rapidmpc, drgona2022differentiable}, while those that do \cite{ref:SG:DC:ExMPC:I,ref:SG:DC:ExMPC:II} target constraints on the state and control trajectories rather than the LMI constraints on the state covariance that arise in CS.

An important line of work has focused on enforcing hard constraints on the output of a neural network.
One class of methods employs differentiable optimization layers to project the network output onto the feasible set \cite{amos2017optnet, agrawal_differentiable_2019, gould_deep_2022}.
These methods accommodate a wide range of constraint types, without restrictions on the number of constraints.
However, they require the solution of an optimization problem, which increases the computational cost in terms of both training and inference.
In the CS problem, imposing the LMI constraints through a differentiable optimization layer would yield an optimization problem of size comparable to the original SDP, thereby offering no computational gains.
%
%
Algorithms that compute the projection of the network's output onto the feasible set in closed form have also been developed.
In particular, HardNet \cite{min2025hardnet} exploits a non-Euclidean distance measure but is limited to linearly independent constraints.
CAffNet \cite{zhao2026caffnet} removes this restriction by computing closed-form, pseudoinverse-based projections onto subsets of the constraints, augmented with a learnable null-space component, and returning the closest feasible candidate.
Despite their computational efficiency, these methods are applicable only to affine constraints.

Iterative constraint enforcement algorithms have also been proposed.
A notable example is DC3 \cite{donti2021dc3}, in which the network predicts a subset of the output variables, and the remaining ones are recovered by solving the equality constraints with a differentiable algorithm.
A gradient-descent procedure then corrects violations of the inequality constraints, while taking steps along the manifold of points that satisfy the equality constraints.
Similarly, HardNet++ \cite{goertzen_hardnet_2026} enforces nonlinear equality and inequality constraints through an iterative, differentiable projection based on damped local linearizations.
Moreover, LMI-net \cite{tang2026lminet} enforces LMI constraints by decomposing the constraint set into the intersection of an affine equality constraint and a Positive Semidefinite (PSD) cone constraint, and applying the Douglas--Rachford algorithm.
Although these iterative methods provide convergence guarantees, terminating after a finite number of iterations introduces a trade-off between computational efficiency and constraint satisfaction.

Finally, the RAYEN framework \cite{tordesillas2026rayen} can enforce LMI constraints on the output of a neural network in closed-form, but it only retains its computationally efficiency if the constraints are independent of the network's input.
The works \cite{jiang1999recurrent}, \cite{Krivachy_2021} also target the solution of SDPs using neural networks, yet \cite{jiang1999recurrent} only guarantees feasibility asymptotically and \cite{Krivachy_2021} uses soft constraints.

Against this backdrop, our primary contributions are:

\begin{enumerate}[label={\textup{(C-\alph*)}}, leftmargin=*, widest=b, align=left]

\item Inspired by the idea of \emph{amortized optimization} \cite{amos_tutorial_2023}, we address the scalability limitations of existing CS algorithms by employing a neural network to obtain fast solutions to the CS SDP.
Moreover, the proposed approach guarantees satisfaction of the chance constraints on the state and control trajectories, as well as of the terminal mean and covariance constraints.

\item We exploit the structure of the CS problem to develop a differentiable feasibility restoration layer that enforces the terminal covariance constraint.
The cost of this layer is limited to a backward Riccati recursion and a convex combination of the network-predicted feedback gains with a gain sequence that satisfies the terminal covariance constraint. 
We then use the resulting feedback gains to tighten the chance constraints on the state and control trajectories, which decouples the mean and covariance steering problems.

\item The resulting mean-steering problem is formulated as a convex Quadratic Program (QP), which we solve efficiently with exact constraint satisfaction via a differentiable optimization layer \cite{agrawal_differentiable_2019}.
The proposed method reduces the solution time of high-dimensional CS problems by \emph{orders of magnitude} compared to state-of-the-art algorithms, without compromising safety.

\item We demonstrate the numerical fidelity of our proposed framework, henceforth referred to as \(\amocs\) (\textbf{AM}ortized \textbf{O}ptimization \textbf{C}ovariance \textbf{S}teering), on two problems of practical interest: quadrotor motion planning and spacecraft proximity operations, both of which require fast computation of the CS control law.

\end{enumerate}

\section{Problem Formulation}\label{sec:problem_formulation}

\subsection{Notation}

We employ standard notation in this article. 
Let \(\Nz \Let \aset{1,2,\ldots}\) 
be the set of natural numbers. Given \(n\in \Nz\), we denote the standard Euclidean vector space by \(\Re^n\), which is assumed to be equipped with the standard norm \(\Re^n \ni x\mapsto \norm{x}\).
We denote the set of symmetric positive semi-definite and positive definite matrices in $\Re^{n\times n}$ by $\psdmat{n}$ and $\pdmat{n}$, respectively.
Given a matrix \(A\),  $\lambda_{\min}(A)$ and $\lambda_{\max}(A)$ denote the minimum and maximum eigenvalues of the matrix \(A\), respectively.
For $A\in \psdmat{n}$, we denote the symmetric positive semi-definite square root of A by $A^{1/2}\in \psdmat{n}$.
We denote the probability of an event by $\mathrm{Pr}(\cdot)$.


\subsection{Problem Statement}

In this section, we formulate the problem of steering the state of a dynamical system from some initial distribution to a terminal one, within a finite horizon.
Fix a horizon \(N \in \Nz\) and let \(n,m,d \in \Nz\).
We consider the following discrete-time, linear, time-invariant dynamical system with stochastic disturbances
\begin{align}
    x_{k+1} = Ax_k + Bu_k + D w_k, \quad k \in \Nz,\label{eq:state_dynamics}
\end{align}
with the following problem data:
\begin{enumerate}[label={\textup{(\ref{eq:state_dynamics}-\alph*)}}, leftmargin=*, widest=b, align=left]

\item \label{prob:data:I} For each \(k\in \Nz\), $x_k\in \Re^n, u_k\in \Re^m$, and \(w_k\in \Re^d\) are the state, control, and disturbance sequences, respectively.
    We assume that $w_k\sim \mathcal{N}(0, I)$ are i.i.d disturbances.
    Moreover, \(A \in \Re^{n\times n}, B \in \Re^{n \times m},\) and \(D \in \Re^{n \times d}\) are the state, control, and disturbance matrices, respectively.
    \item \label{prob:data:II} We denote the mean and covariance of the distribution of $x_k$ as $\mu_k \Let \mathbb{E}[x_k]$  and $\Sigma_k \Let \mathbb{E}[(x_k - \mu_k)(x_k - \mu_k)\t]$, respectively.
    \item \label{prob:data:III} The initial state belongs to a normal distribution, $x_0 \sim \mathcal{N}(\mu_i, \Sigma_0)$, and we also assume that $\Sigma_0, DD\t \in \mathbb{S}_{++}^n$, so that the state covariance remains positive definite along the horizon~\cite{rapakoulias_discrete-time_2023}.
\end{enumerate}
\textbf{Constraints.} We impose probabilistic chance constraints on the state and control trajectories.
Fix \(J_x,J_u\in\Nz\); for each \(k=0,\ldots,N-1\), the constraint data consist of vectors \(\alpha^x_{j_x,k}\in\Re^n\), \(\alpha^u_{j_u,k}\in\Re^m\), scalars \(\beta^x_{j_x,k},\beta^u_{j_u,k}\in\Re\), and prescribed risk levels \(\varepsilon^x_{j_x,k},\varepsilon^u_{j_u,k}\in(0,0.5]\), for \(j_x=1,\ldots,J_x\) and \(j_u=1,\ldots,J_u\), and the corresponding chance constraints are
\begin{subequations}
\begin{align}
    \mathrm{Pr}\bigl((\alpha^x_{j_x,k})\t x_k\le\beta^x_{j_x,k}\bigr)&\ge1-\varepsilon^x_{j_x,k},\label{eq:state_chance_constraints_pr}\\
    \mathrm{Pr}\bigl((\alpha^u_{j_u,k})\t u_k\le\beta^u_{j_u,k}\bigr)&\ge1-\varepsilon^u_{j_u,k}.\label{eq:control_chance_constraints_pr}
\end{align}
\end{subequations}
Each risk level specifies the maximum permitted violation probability for the corresponding scalar inequality.
In the sequel, we suppress the constraint and time indices on these data and write \((\alpha_x,\beta_x,\varepsilon_x)\) and \((\alpha_u,\beta_u,\varepsilon_u)\) for a single state and control constraint, respectively.
All such constraints are understood to be imposed for their respective indices.

\noindent\textbf{Terminal specifications.} The terminal specifications are a prescribed mean \(\mu_f\in\Re^n\) and a prescribed covariance bound \(\Sigma_f\in\mathbb{S}_{++}^n\).
That is,
we require \(\mu_N=\mu_f\) and \(\Sigma_N\preceq\Sigma_f\).
The latter condition bounds the terminal dispersion in every direction, and is desirable in practice since it represents a smaller dispersion of the terminal states \cite{bakolas_finite-horizon_2018}.
The exact terminal covariance condition \(\Sigma_N=\Sigma_f\) is another standard specification; the framework developed in this article addresses only the upper-bound version of the problem.

\noindent\textbf{Control parametrization.} We seek a control policy 
\begin{align}\label{eq:st:fb:con:pol}
    u_k=K_k(x_k-\mu_k)+v_k\quad k=0,\ldots,N-1,
\end{align}
where the matrices \(K_k\in\Re^{m\times n}\) and vectors \(v_k\in\Re^m\) are to be designed.
In particular, \(\mathbb{E}[u_k] \teL v_k\), so that \(v_k\) determines the mean control and \(K_k\) determines the response to deviations of the state from its mean.
Under this policy, the mean and covariance dynamics are
\begin{align}
    \mu_{k+1}&=A\mu_k+Bv_k,\label{eq:mean_dynamics}\\
    \Sigma_{k+1}&=A\Sigma_kA\t+BK_k\Sigma_kA\t+A\Sigma_kK_k\t B\t\notag\\
    &\quad+BK_k\Sigma_kK_k\t B\t+DD\t.\label{eq:covariance_dynamics}
\end{align}
Moreover, the Gaussian assumptions in \ref{prob:data:I} and \ref{prob:data:III}, together with the affine policy \eqref{eq:st:fb:con:pol}, imply that the state and control remain Gaussian~\cite{rapakoulias_discrete-time_2023}.  

\noindent\textbf{Objective function.} Let \(Q_\mu,Q_\Sigma\in\mathbb{S}_{+}^n\) and \(R_\mu,R_\Sigma\in\mathbb{S}_{++}^m\) be given state and control weighting matrices.
For the policy \eqref{eq:st:fb:con:pol}, we consider the quadratic performance index
\begin{align}\label{eq:quadratic_performance_index}
    J\Let\sum_{k=0}^{N-1}\Big(&\mu_k\t Q_\mu\mu_k+v_k\t R_\mu v_k\notag\\
    &+\mathbb{E}\big[(x_k-\mu_k)\t Q_\Sigma(x_k-\mu_k)\big]\notag\\
    &+\mathbb{E}\big[(u_k-v_k)\t R_\Sigma(u_k-v_k)\big]\Big).
\end{align}
The first two terms penalize the mean state and control, while the remaining terms penalize their dispersion about the corresponding means.
It is noted that a mean reference tracking cost could be used for the first term instead of the mean state cost $\mu_k\t Q_\mu \mu_k$.
The objective \eqref{eq:quadratic_performance_index} uses different weights $Q_\mu, R_\mu$ and $Q_\Sigma, R_\Sigma$ for the mean and covariance trajectories, respectively, which allows for better tuning and better numerical conditioning than the standard formulation in \cite{rapakoulias_discrete-time_2023}, in which $Q_\mu = Q_\Sigma=Q$ and $R_\mu = R_\Sigma=R$.
Using the definition of \(\Sigma_k\) and the identity \(u_k-v_k=K_k(x_k-\mu_k)\), the performance index \eqref{eq:quadratic_performance_index} becomes
\begin{align}\label{eq:non_convex_objective}
    J=\sum_{k=0}^{N-1}\Big(&\tr(Q_\Sigma\Sigma_k)+\tr(R_\Sigma K_k\Sigma_kK_k\t)\notag\\
    &+\mu_k\t Q_\mu\mu_k+v_k\t R_\mu v_k\Big).
\end{align}

Following \cite{rapakoulias_discrete-time_2023}, the state and control chance constraints are written as
\begin{subequations}
\begin{align}
    &\Phi^{-1}(1-\varepsilon_x) \sqrt{\alpha_x\t \Sigma_k \alpha_x} + \alpha_x\t \mu_k \le \beta_x, \label{eq:state_chance_constraints}\\
    &\Phi^{-1}(1-\varepsilon_u) \sqrt{\alpha_u\t K_k \Sigma_k  K_k\t \alpha_u} + \alpha_u\t v_k \le \beta_u, \label{eq:control_chance_constraints}
\end{align}
\end{subequations}
where $\Phi^{-1}(\cdot)$ denotes the inverse of the cumulative distribution function of the Gaussian distribution.
Notice that the chance constraints in \eqref{eq:state_chance_constraints} and \eqref{eq:control_chance_constraints} are \emph{non-convex} in the decision variables, both due to the factor $K_k \Sigma_k  K_k\t$ and due to the square root.

With the preceding ingredients in place, the constrained mean-covariance steering problem is the following finite-horizon optimal control problem
\begin{subequations}\label{eq:non_convex_cs_ocp}
\begin{align}
\min_{\mu_k,\Sigma_k,v_k,K_k}\quad&J\quad\text{given by \eqref{eq:non_convex_objective}},\\
    \text{s.t.}\quad&\text{dynamics \eqref{eq:mean_dynamics}--\eqref{eq:covariance_dynamics}},\\
    &\text{chance constraints \eqref{eq:state_chance_constraints}--\eqref{eq:control_chance_constraints}},\\
    &\mu_0=\mu_i,\quad\Sigma_0=\Sigma_i,\\
    &\mu_N=\mu_f,\quad\Sigma_N\preceq\Sigma_f.
\end{align}
\end{subequations}
%
%
Notice that \eqref{eq:non_convex_cs_ocp} is generally \emph{non-convex}. Indeed, the objective in \eqref{eq:non_convex_cs_ocp} is non-convex with respect to the optimization variables $\Sigma_k, K_k$ due to the factor $K_k \Sigma_k K_k\t$.
The covariance dynamics \eqref{eq:covariance_dynamics} are non-convex equality constraints due to the factors $K_k \Sigma_k, \Sigma_k K_k\t$, and $K \Sigma_k K\t$, and the square-root terms in the chance constraints, as indicated before, are non-convex.

To obtain a convex formulation of the optimization problem in~\eqref{eq:non_convex_cs_ocp}, \cite{rapakoulias_discrete-time_2023} introduces the optimization variable $U_k = K_k \Sigma_k$ along with the convex, exact relaxation $Y_k \succeq U_k \Sigma_k^{-1} U_k\t$, and exploits a conservative linearization of the square root in the chance constraints around some reference trajectory.
Finally, the constrained, coupled mean-covariance steering problem is formulated as follows
\begin{empheqboxed}
\begin{subequations}\label{eq:convex_cs_sdp}
\begin{align}
    \min_{\Sigma_k, U_k, Y_k, \mu_k, v_k} & \sum_{k=0}^{N-1} \Big(\tr(Q_\Sigma \Sigma_k) + \tr(R_\Sigma Y_k) \notag\\
    &\qquad\quad + \mu_k\t Q_\mu \mu_k + v_k\t R_\mu v_k\Big)\\
    \text{s.t.}\quad &\mu_{k+1} = A\mu_k + B v_k \\
    &\Sigma_{k+1} = A\Sigma_k A\t + B U_k A\t + AU_k\t B\t \notag\\
    &\qquad\quad + B Y_k B\t + DD\t,\\
    &\begin{bmatrix}
        \Sigma_k & U_k\t \\ U_k & Y_k
    \end{bmatrix} \succeq 0, \\
    &\ell\t \Sigma_k \ell + \alpha_x\t \mu_k \le \beta_x, \label{eq:linearized_state_chance_constaints}\\
    &e\t Y_k e + \alpha_u\t v_k \le \beta_u, \label{eq:linearized_control_chance_constaints} \\
    & \mu_0 = \mu_i,\quad \Sigma_0 = \Sigma_i,\\
    & \mu_N = \mu_f,\quad \Sigma_N \preceq \Sigma_f,
\end{align}
\end{subequations}
\end{empheqboxed}
\noindent
where \eqref{eq:linearized_state_chance_constaints} and \eqref{eq:linearized_control_chance_constaints} represent the linearized state and control chance constraints 
and, for compactness of notation, the resulting covariance coefficients are represented by fixed vectors \(\ell\in\Re^n\) and \(e\in\Re^m\).

Problem~\eqref{eq:convex_cs_sdp} is a convex SDP, which can be handled by off-the-shelf solvers.
However, the size of this problem scales rapidly with the dimension of state $x_k$ and the size of the horizon $N$, thus hindering its use in real-time applications.
Moreover, the numerical solution of SDPs can be numerically fragile and are highly dependent on the conditioning of the optimization problem \cite{roux2018semidefinite}.
Obtaining a solution to this optimization problem fast while providing hard guarantees for the terminal constraints and the chance constraints is the focus of this paper.
It is noted that the terminal condition $\Sigma_N \preceq \Sigma_f$ is often used for tractability reasons, and it will be used in our framework as well.
Lastly, we remark that our proposed framework does not require linearization of the chance constraints, using~\eqref{eq:state_chance_constraints} and~\eqref{eq:control_chance_constraints} instead of~\eqref{eq:linearized_state_chance_constaints} and~\eqref{eq:linearized_control_chance_constaints}, and thus eliminating the (sometimes non-trivial and expensive) task of computing a reference trajectory.

\section{Amortized Optimization for Covariance Steering}
\begin{figure*}[t]
    \centering
    \includegraphics[width=\textwidth]{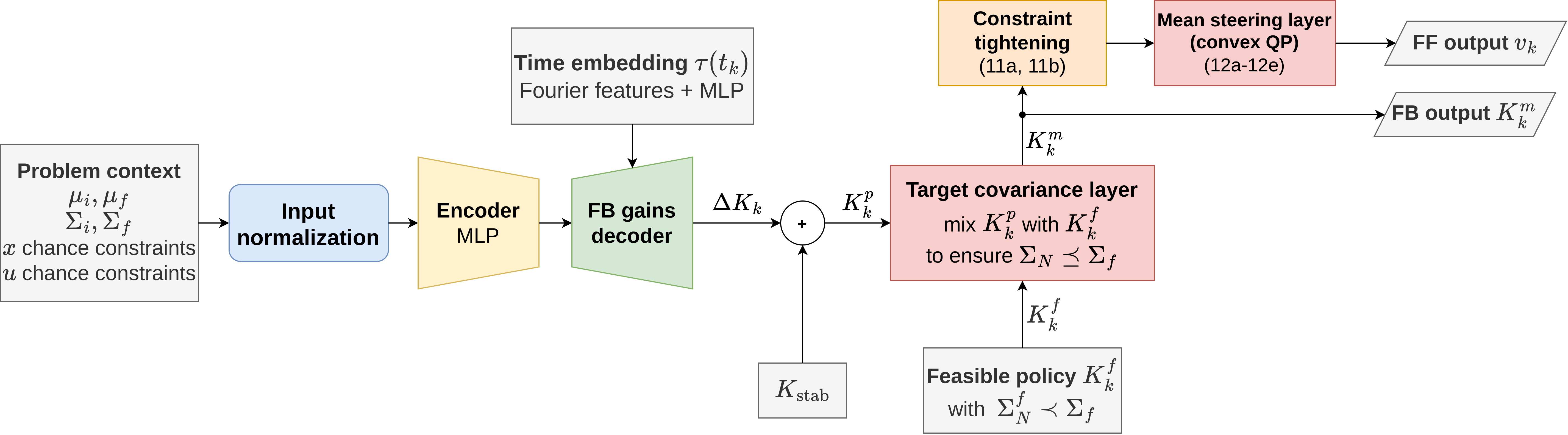}
    \caption{Amortized optimization model structure.}
    \label{fig:deep_explicit_cs_model_diagram}
\end{figure*}

We exploit ideas from \emph{amortized optimization} \cite{amos_tutorial_2023} to ``spread out" the cost of solving the covariance steering SDP into the cost of training a neural network model.
We avoid solving large-scale SDPs entirely by exploiting a self-supervised training approach.
During training, the neural network model interacts directly with the objective function of the covariance steering problem, rather than minimizing a regression loss from SDP solutions, as in \emph{behavioral cloning} methods \cite{amos_tutorial_2023}.
Our proposed framework receives the desired mean and covariance boundary conditions as inputs along with the parameters of the chance constraints \eqref{eq:state_chance_constraints}, \eqref{eq:control_chance_constraints} and it outputs a sequence of feedforward controls $v_k$ and feedback gain matrices $K^m_k$, such that the resulting trajectory minimizes \eqref{eq:non_convex_objective} while respecting the chance constraints, and such that the terminal state distribution satisfies $\mu_N = \mu_f$ and $\Sigma_N \preceq \Sigma_f$.  
We guarantee satisfaction of the chance constraints and the terminal constraints by including a differentiable convex optimization layer and a differentiable feasibility restoration layer in the model.
A diagram of the model architecture is presented in Figure~\ref{fig:deep_explicit_cs_model_diagram}, while details on each component are provided in the following sections.

\subsection{MLP Encoder and Decoder}

The neural network part of \(\amocs\) consists of an MLP encoder and a single decoder shared across all time steps. 
In addition to the encoder output, the decoder receives a time parameterization as input, enabling it to distinguish between time steps, and outputs a feedback gain correction $\Delta K_k$.
The correction $\Delta K_k$ is added to some reference gain $K_{\mathrm{stab}}$ to form the predicted feedback gains $K_k^p$.
The gain $K_{\mathrm{stab}}$ can be chosen to render the matrix $A + B K_{\mathrm{stab}}$ Schur stable.
The use of $K_{\mathrm{stab}}$ enhances stability during the initial phases of the training process, and as the training process progresses, the predicted difference $\Delta K_k$ might become large, to the point that $K_k^p$ differs significantly from $K_{\mathrm{stab}}$. 

\subsection{Target Covariance Layer}\label{sec:target_covariance_layer_summary}

The target covariance layer is a feasibility restoration layer that modifies the predicted gains $K_k^p$ in order to ensure that the terminal constraint $\Sigma_N \preceq \Sigma_f$ is satisfied.
This is a differentiable layer, which means that it is included in the backpropagation process.
Intuitively, this can be understood as the analog of optimizing under actuator constraints rather than solving an unconstrained optimization problem and then saturating the control inputs during run-time.
The layer operates by ``mixing'' the predicted gains $K^p_k$ with some policy, henceforth referred to as the \emph{feasible policy}, which achieves $\Sigma^f_N \prec \Sigma_f$ to obtain the mixed policy $K^m_k$.
Here, the term ``feasible'' refers only to the terminal covariance constraint.
The feasible policy $K_k^f$ is computed in closed form using a Riccati recursion.
The degree to which the policies are mixed is controlled by a mixing gain, $\gamma$, also computed in closed form.
The mathematical formulation of this layer is presented in detail in Section~\ref{sec:target_covariance_layer}.

\subsection{Mean Steering Layer}

To guarantee satisfaction of the terminal constraint $\mu_N = \mu_f$ and the chance constraints \eqref{eq:state_chance_constraints}, \eqref{eq:control_chance_constraints}, we use a differentiable convex optimization layer, implemented using \mbox{CVXPYlayers} \cite{agrawal_differentiable_2019}.
Once the feedback gains $K_k^m$ have been computed, we can propagate the covariance dynamics \eqref{eq:covariance_dynamics} to compute the covariance trajectory $\Sigma_k$.
Then, the terms $\Phi^{-1}(1-\varepsilon_x) \sqrt{\alpha_x\t \Sigma_k \alpha_x}$ and $\Phi^{-1}(1-\varepsilon_u) \sqrt{\alpha_u\t K^m_k \Sigma_k  (K^m_k)\t \alpha_u}$ become constant and the chance constraints are expressed in the following, linear form
\begin{subequations} \label{eq:tightened_chance_constraints}
\begin{align}
    &\alpha_x\t \mu_k \le \tilde{\beta}_x, \label{eq:tightened_state_chance_constraints}\\
    &\alpha_u\t v_k \le \tilde{\beta}_u, \label{eq:tightened_control_chance_constraints}
\end{align}
\end{subequations}
where $\tilde{\beta}_x \Let \beta_x - \Phi^{-1}(1-\varepsilon_x) \sqrt{\alpha_x\t \Sigma_k \alpha_x}$ and $\tilde{\beta}_u \Let \beta_u - \Phi^{-1}(1-\varepsilon_u) \sqrt{\alpha_u\t K^m_k \Sigma_k  (K^m_k)\t \alpha_u}$.
Note that the learned gains $K_k^m$ are not guaranteed \textit{a priori} to render the tightened chance constraints \eqref{eq:tightened_chance_constraints} feasible.
We refer to such cases as \emph{artificially infeasible} problems, and describe below a training procedure that discourages their occurrence.
In all of our numerical experiments, the trained network produced gains that yielded feasible tightened constraints for every test instance.
Importantly, whenever \(\amocs\) returns a solution, this solution satisfies the terminal and chance constraints by construction; that is, \(\amocs\) is \textit{sound}, and its safety is ensured by the target covariance layer and the mean steering layer even for inaccurate network predictions.

Overall, the Mean Steering Layer (MSL) solves the following convex quadratic program (QP)
\begin{subequations}\label{eq:mean_qp}
\begin{align}
    \min_{\mu_k, v_k, \sigma_{x}, \sigma_u} & \sum_{k=0}^{N-1} \left(\mu_k\t Q_\mu \mu_k + v_k\t R_\mu v_k \right) \notag\\
    &+ \sum_{k=0}^{N-2} \left( \gamma_{\sigma_x} \sum_{j=0}^{J_x-1} \sigma_{x,j}^2 + \gamma_{\sigma_u}\sum_{j=0}^{J_u-1} \sigma_{u,j}^2 \right)\\
    \text{s.t.}\quad &\mu_{k+1} = A\mu_k + B v_k \\
    &\alpha_x\t \mu_k \le \tilde{\beta}_x + \sigma_x, \label{eq:slack_state_chance_constaints}\\
    &\alpha_u\t v_k \le \tilde{\beta}_u + \sigma_u, \label{eq:slack_control_chance_constaints} \\
    & \mu_0 = \mu_i,\quad \mu_N = \mu_f,
\end{align}
\end{subequations}
where the slack variables $\sigma_x$ and $\sigma_u$ are vectors of size $J_x$ and $J_u$ with one such vector used for each time step $k$, and $\gamma_{\sigma_x}, \gamma_{\sigma_u}$ are large positive weights.
Since chance constraints are not imposed at the terminal time, only $N-1$ slack variables are used.
Assuming that the original problem design is feasible, the slack variables are used to help the network learn to output gains $K_k^m$ that yield feasible chance constraints.
In particular, the slack variables allow us to keep artificially infeasible problems in the training data and penalize the constraint slacks $\alpha_x\t \mu_k - \tilde{\beta_k}$ and $\alpha_u\t v_k - \tilde{\beta}_u$ in the training loss function (see Section~\ref{sec:nn_loss_function}).
Otherwise, if artificially infeasible problems were removed from the training data, the network would not be able to learn which gains $K_k^m$ yield feasible chance constraints.
During run-time, the slack variables can be removed so that the user receives a failure signal 
in cases of an artificially infeasible problem, which can be used to switch to a fallback controller.

Since the mean QP is solved in a differentiable optimization layer, its solution affects the output $K_k^m$ of the network through the backpropagation process.
This means that the network learns to output gains $K_k^m$ which yield feasible chance constraints and minimum mean steering cost.

\subsection{Training Loss Function}\label{sec:nn_loss_function}
The training loss function used for training the neural network is given by
\begin{equation}\label{eq:training_loss_function}
\begin{split}
    \mathcal{L}(\theta) = \mathbb{E}_{\mathcal{D}}\Bigg[
  &\frac{1}{c_p}\sum_{k=0}^{N-1}\Big(\mathrm{tr}(Q\Sigma_k) + \mathrm{tr}(R K_k^m \Sigma_k K_k^{m\t})\Big)\\
  &+ \gamma_{cx} \sum_{k=0}^{N-2}\sum_{j=1}^{J_x} \mathrm{ReLU}^2\big(\alpha_{x,j}\t \mu_k - \tilde\beta_{x,j,k}\big)\\
  &+ \gamma_{cu} \sum_{k=0}^{N-2}\sum_{j=1}^{J_u} \mathrm{ReLU}^2\big(\alpha_{u,j}\t v_k - \tilde\beta_{u,j,k}\big)\\
  &+ \gamma_m (1-\gamma)^2 \Bigg],
\end{split}
\end{equation}
where $c_p \Let \mathrm{tr}(\Sigma_0) + \mathrm{tr}(\Sigma_f)$ is an empirical scaling factor, $\gamma_{cx}, \gamma_{cu}, \gamma_{m} >0$ are weighting constants, $\mathcal{D}$ is the set of training problems in a batch, and $\mathrm{ReLU}(\cdot)$ is the rectified linear unit function.
Several objectives are encoded in the loss function \eqref{eq:training_loss_function}.
First, the covariance trajectory cost is included as in \eqref{eq:non_convex_objective}.
Then, the chance constraint slack variables are penalized to promote gains $K_k^m$ that yield feasible chance constraints.
The term $\gamma_m(1-\gamma)^2$ is added to the loss function to discourage the use of the Target Covariance Layer and promote gains $K_k^p$ that satisfy the terminal covariance constraint $\Sigma^p_N \preceq \Sigma_f$; see equation~\eqref{eq:gamma:def} in Section~\ref{sec:target_covariance_layer} below.
We remark that the reason for disincentivizing the use of the Target Covariance Layer is that this layer only guarantees satisfaction of the terminal covariance constraint, without preserving optimality.
Lastly, the expectation of the training loss in \eqref{eq:training_loss_function} is taken over the samples in each training batch.
\section{Target Covariance Layer}\label{sec:target_covariance_layer}

In this section, we develop an algorithm that modifies the feedback policy $K_k^p$ predicted by the neural network so that the resulting covariance trajectory satisfies the terminal covariance constraint $\Sigma_N \preceq \Sigma_f$.
Using a backward Riccati recursion, we compute the feasible policy described in Section~\ref{sec:target_covariance_layer_summary}, which satisfies the strict constraint $\Sigma_N \prec \Sigma_f$.
Then, given the feasible policy $K^f_k$ and the policy $K_k^p$, we provide a closed-form mixing algorithm that outputs a policy $K_k^m$ satisfying $\Sigma_N \preceq \Sigma_f$.
It is noted that the feasible policy is designed only to satisfy the terminal covariance constraint, without necessarily being optimal, while the mixed policy also minimizes the steering cost.

\subsection{The Mixing Algorithm}

We first present some useful results that will be exploited in the main result of this section.

\begin{lemma}\label{lem:loewner_transpose_transformation}
    Let symmetric matrices $A,B \in \Re^{n\times n}$ such that $A \preceq B$.
    Then, for any matrix $K \in \Re^{m\times n}$ it holds that
    \begin{align*}
        K A K\t \preceq K B K\t.
    \end{align*}
    If, additionally, $A \prec B$ and 
    $\mathrm{rank}(K)=m$, then
    \begin{align*}
      K A K\t \prec K B K\t.    
    \end{align*}
\end{lemma}

\begin{proof}
    If $A \preceq B$, then the difference $C \Let B-A \succeq 0$.
    Let $x\in \Re^m$ be an arbitrary vector.
    Since $C \succeq 0$, it follows that $x\t K C K\t x = (K\t x)\t C (K\t x) \ge 0$.
    Therefore, $K C K\t \succeq 0$, which implies that $K (B-A)K\t \succeq 0$, and thus $K A K\t \preceq K B K\t$.
    If, additionally, $\mathrm{rank}(K) = m$ and the strict order $A\prec B$ holds, then $K C K\t \succ0$ and $K A K\t \prec K B K\t$.
    This completes the proof.
\end{proof}

\begin{lemma}\label{lem:loewner_order_conjugacy}
    Let $M \in \mathbb{R}^{p\times q}$. If $M M\t \preceq I_p$, then $M\t M \preceq I_q$.
\end{lemma}

\begin{proof}
    For a symmetric matrix $S$, the inequality $S \preceq I$ holds if and only if $\lambda_{\max}(S) \le 1$.
    Hence, $MM\t \preceq I_p$ gives $\lambda_{\max}(MM\t) \le 1$.
    The matrices $MM\t$ and $M\t M$ are positive semidefinite and share the same
    nonzero eigenvalues, so that $\lambda_{\max}(M\t M) = \lambda_{\max}(MM\t) \le 1$.
    Since $M\t M$ is symmetric, this yields $M\t M \preceq I_q$.
\end{proof}

To establish that the mixed policy satisfies the terminal covariance constraint, we first derive a one-step covariance bound for a covariance-weighted combination of two feedback gains.

\begin{lemma}\label{lem:mixing_loewner_order}
    Let $\Sigma_1, \Sigma_2 \in \pd{n}$ be covariance matrices,  let $K_1, K_2 \in \Re^{m\times n}$ be feedback gains. Let $\gamma \in [0,1]$, and define
    \begin{align}
        \bar K &\Let (\gamma K_1\Sigma_1 + (1-\gamma)K_2\Sigma_2)\bar\Sigma^{-1},\\
                \bar\Sigma &\Let \gamma\Sigma_1 + (1-\gamma)\Sigma_2 \succ 0.
    \end{align}
    %
    %
    Then,
    \begin{align}\label{eq:lem_mixing_loewner_order_result}
        (A+B\bar K)\bar\Sigma&(A+B\bar K)\t \notag\\
        &\preceq \gamma(A+BK_1)\Sigma_1(A+BK_1)\t \notag \\
        &\quad + (1-\gamma)(A+BK_2)\Sigma_2(A+BK_2)\t.
    \end{align}
\end{lemma}
\begin{proof}
    For any $K$ and $\Sigma \succeq 0$ we can write
    \begin{align*}
        (A+BK)\Sigma(A+BK)\t = GL(K,\Sigma)G\t,    
    \end{align*}
     where $G \in \Re^{n\times(n+m)}$ and $L \in \Re^{(n+m) \times (n+m)}$ are given by
    \begin{align*}
        G &\Let [A\ B] \in  \Re^{n\times(n+m)}, \\
        L(K,\Sigma) &\Let \begin{bmatrix} I \\ K \end{bmatrix} \Sigma \begin{bmatrix} I \\ K \end{bmatrix}\t
        = \begin{bmatrix} \Sigma & \Sigma K\t \\ K\Sigma & K\Sigma K\t \end{bmatrix} \succeq 0.
    \end{align*}

Using these definitions of $L$ and $G$, it suffices to prove the following equivalent form of \eqref{eq:lem_mixing_loewner_order_result}:
\begin{align}\label{eq:lem_mixing_loewner_order_reformulated_result}
    G L(\bar K, \bar \Sigma) G\t \preceq G \bigl(\gamma L(K_1, \Sigma_1) + (1-\gamma)L(K_2, \Sigma_2)\bigr) G\t.
\end{align}
    To this end, define $\bar L$ as
    \begin{align*}
        \bar L \Let \gamma L(K_1,\Sigma_1) + (1-\gamma) L(K_2,\Sigma_2) \succeq 0.
    \end{align*}
    We can write $\bar L$ in matrix form as
    \begin{align*}
        &\bar L = \begin{bmatrix} \bar\Sigma & \bar U\t \\ \bar U & \bar X \end{bmatrix}, \\
        &\bar U \Let \gamma K_1\Sigma_1 + (1-\gamma)K_2\Sigma_2 = \bar K\bar\Sigma, \quad \\
        &\bar X \Let \gamma K_1\Sigma_1K_1\t + (1-\gamma)K_2\Sigma_2K_2\t.
    \end{align*}
    Since $\bar\Sigma \succ 0$, the Schur complement \cite{boyd_convex_2004} of $\bar L \succeq 0$ yields
    \begin{align*}
        \bar X \succeq \bar U\bar\Sigma^{-1}\bar U\t = \bar K\bar\Sigma\bar K\t.    
    \end{align*}
    We compute $\bar L - L(\bar K,\bar\Sigma) =  \mathrm{diag}\left(0,\ \bar X - \bar K\bar\Sigma\bar K\t\right)$ and we notice that $\bar L - L(\bar K,\bar\Sigma) \succeq 0$.
    Multiplying the inequality $\bar L - L(\bar K,\bar\Sigma) \succeq 0$ by $G$ from the left and $G\t$ from the right, and applying Lemma~\ref{lem:loewner_transpose_transformation}, we obain the reformulated expression \eqref{eq:lem_mixing_loewner_order_reformulated_result} of the desired result \eqref{eq:lem_mixing_loewner_order_result}.
\end{proof}

The next result provides an explicit rule for mixing the predicted policy with a feasible policy to satisfy the terminal covariance constraint.

\begin{theorem}\label{lem:cov_mixing}
    Let \(K_k^f,K_k^p\in\Re^{m\times n}\), \(k=0,\ldots,N-1\), denote the feasible and predicted feedback gains, respectively, and let \(\Sigma_k^f,\Sigma_k^p\in \pdmat{n}\), \(k=0,\ldots,N\), denote their corresponding covariance trajectories generated from the common initial covariance \(\Sigma_0^f=\Sigma_0^p=\Sigma_0\).
    Define the symmetric matrices $M^f,M^p\in\mathbb{R}^{n\times n}$ by
    \begin{align*}
        M^f \Let \Sigma_f-\Sigma_N^f,
        \quad
        M^p \Let \Sigma_f-\Sigma_N^p,
    \end{align*}
    and assume that \(M^f\succ 0\), that is, the feasible policy satisfies \(\Sigma_N^f\prec\Sigma_f\).
    Let \((M^f)^{1/2}\) denote the symmetric positive-definite square root of \(M^f\), and define
    \begin{align}
        \mu_{\min} \Let \lambda_{\min}\bigl((M^f)^{-1/2}(M^p-M^f)((M^f)^{-1/2})\t \bigr).
    \end{align}
    Choose the mixing weight
    \begin{align} \label{eq:gamma:def}
        \gamma \Let
        \begin{cases}
            1, & \text{if } M^p\succeq0,\\
            -1/\mu_{\min}, & \text{otherwise}.
        \end{cases}
    \end{align}
    For each \(k=0,\ldots,N-1\), define the mixed feedback gain
    \begin{align}\label{eq:mixed_gain_definition}
        K_k^m \Let 
        \bigl(\gamma K_k^p\Sigma_k^p+(1-\gamma)K_k^f\Sigma_k^f\bigr)
        \bigl(\gamma\Sigma_k^p+(1-\gamma)\Sigma_k^f\bigr)^{-1}.
    \end{align}
    Then, the covariance trajectory \(\Sigma_k^m\), \(k=0,\ldots,N\), generated by \(\Sigma_{k+1}^m =(A+BK_k^m)\Sigma_k^m(A+BK_k^m)\t+DD\t\) for all \(k=0,\ldots,N-1,\) with \(\Sigma_0^m=\Sigma_0\), satisfies the terminal constraint \(\Sigma_N^m\preceq\Sigma_f\).
\end{theorem}
\begin{proof}
     If $M^p \succeq 0$, then $\gamma = 1$, $K^m_k = K^p_k$, and the claim holds trivially.
    Therefore, without loss of generality, we assume that $M^p \not\succeq 0$, that is, $M^p$ has at least one negative eigenvalue, and thus there exists a vector $v \neq 0$ such that $v\t M^p v < 0$.
    Our proof consists of three steps:
    
\begin{enumerate}[label={\textup{(\ref{lem:cov_mixing}-\alph*)}}, leftmargin=*, widest=b, align=left]

\item  \textit{Step 1 (mixing weight):}
    Define the symmetric matrix $Z \Let (M^f)^{-\half}(M^p - M^f)((M^f)^{-\half})\t$, and write $I + Z = (M^f)^{-\half}M^p((M^f)^{-\half})\t$.
    Let $x \Let ((M^f)^{\half})\t v \ne 0$.
    It follows that
    \begin{align*}
        x\t (I + Z) x = v\t M^p v < 0.
    \end{align*}
    %
  The Rayleigh quotient inequality yields
    \begin{align*}
        \lambda_{\min}(I+Z) \leq \frac{x\t (I+Z) x}{x\t x} < 0.
    \end{align*}
    Therefore, $\lambda_{\min}(I+Z) = 1 + \mu_{\min} < 0$, which implies that $\mu_{\min} < -1$, and thus $\gamma = -1/\mu_{\min} \in (0,1)$.

    Every eigenvalue $\mu_i$ of $Z$ satisfies $1 + \gamma\mu_i \geq 1 + \gamma\mu_{\min} = 0$, and thus $I + \gamma Z \succeq 0$.
    Hence, we can write
    \begin{align}\label{eq:mix_terminal}
        \gamma M^p + (1-\gamma) M^f &= M^f + \gamma(M^p - M^f) \\ &= (M^f)^{\half}(I + \gamma Z)((M^f)^{\half})\t \notag \\ &\succeq 0. \notag
    \end{align}

    \item  \textit{Step 2 (upper bound):}
    For each $k=0,\ldots, N$, define
    \begin{align*}
        \bar\Sigma_k \Let \gamma\Sigma_k^p+(1-\gamma)\Sigma_k^f.
    \end{align*}
    
    From the problem data \ref{prob:data:III}, the covariance trajectory generated from the feasible policy satisfies \(\Sigma_k^f\succ 0\), and hence, since \(\gamma\in(0,1)\), it holds that \(\bar\Sigma_k\succeq(1-\gamma)\Sigma_k^f\succ 0.\)
    Therefore, the mixed gain $K_k^m$ in \eqref{eq:mixed_gain_definition} is well-defined for each $k=0,\ldots,N-1$.
    
    We show by induction that $\Sigma^m_k \preceq \bar\Sigma_k$. For $k = 0$, $\Sigma^m_0 = \Sigma_0 = \bar\Sigma_0$ and the inductive assumption holds with equality. Assuming $\Sigma^m_k \preceq \bar\Sigma_k$ we can write
    \begin{align*}
        \Sigma^m_{k+1}
        &= (A + B K^m_k)\Sigma^m_k(A + B K^m_k)\t + DD\t \\
        &\preceq (A + BK^m_k)\bar\Sigma_k(A + BK^m_k)\t + DD\t \\
        &\preceq \gamma\big[(A + BK^p_k)\Sigma^p_k(A + BK^p_k)\t + DD\t\big] \\
        &\quad + (1-\gamma)\big[(A + BK^f_k)\Sigma^f_k(A + BK^f_k)\t + DD\t\big] \\
        &= \bar\Sigma_{k+1},
    \end{align*}
    where the first inequality follows from Lemma~\ref{lem:loewner_transpose_transformation} and the second from Lemma~\ref{lem:mixing_loewner_order}.

    \item  \textit{Step 3 (terminal constraint satisfaction)}
    Combining Step 2 at $k = N$ with \eqref{eq:mix_terminal} we obtain
    \begin{align*}
        \Sigma_f - \Sigma^m_N \succeq \Sigma_f - \bar\Sigma_N = \gamma M^p + (1-\gamma)M^f \succeq 0.
    \end{align*}
\end{enumerate}
The assertion stands established.
\end{proof}

\subsection{Feasible Policy Design}

The mixed policy $K_k^m$ computed in Theorem~\ref{lem:cov_mixing} requires a feasible feedback policy, that is, a policy that satisfies the strict terminal constraint $\Sigma_N^f \prec \Sigma_f$.
This constraint is satisfied whenever the feasible policy satisfies the \textit{tightened} terminal constraint $\Sigma_N^f \preceq \tilde{\Sigma}_f \Let \Sigma_f - \eps I$, where $0 < \eps$ is a small constant.
In this subsection, we compute such a policy with a single backward Riccati recursion.
For notational convenience, for some policy $K_k \in \Re^{m\times n}$, let $F_k \Let A + B K_k$ and $W \Let DD\t$.
Then, the state covariance is propagated as
\begin{align}\label{eq:covariance_propagation}
    \Sigma_{k+1} = F_k \Sigma_k F_k\t + W.
\end{align}

Fix a weight $R \in \pd{m}$ and let $P_N \Let \tilde{\Sigma}_f^{-1}$.
The feasible gains $K_k^f$ are computed backward in time, for $k = N-1, \ldots, 0$, using the recursion
\begin{subequations}\label{eq:reference_recursion}
\begin{align}
    T_{k+1} &\Let I - P_{k+1}^{1/2} W P_{k+1}^{1/2}, \label{eq:T_def}\\
    \Pi_{k+1} &\Let P_{k+1}^{1/2} T_{k+1}^{-1} P_{k+1}^{1/2}, \label{eq:Pi_def}\\
    H_{k+1} &\Let R + B\t \Pi_{k+1} B, \label{eq:H_def}\\
    K_k^f &\Let -H_{k+1}^{-1} B\t \Pi_{k+1} A, \label{eq:optimal_gains}\\
    P_k &\Let N_k(K_k^f), \label{eq:riccati_recursion}
\end{align}
\end{subequations}
where, for a gain $K_k \in \Re^{m\times n}$,
\begin{align}\label{eq:N_k}
    N_k(K_k) \Let F_k\t \Pi_{k+1} F_k + K_k\t R K_k.
\end{align}
The recursion~\eqref{eq:reference_recursion} is essentially a homogeneous Riccati recursion.
If $T_{k+1} \succ 0$, then $T_{k+1}^{-1} \succ 0$, and Lemma~\ref{lem:loewner_transpose_transformation} yields $\Pi_{k+1} \succeq 0$.
Hence, $H_{k+1} \succeq R \succ 0$, and $P_k \succeq 0$, since both terms in~\eqref{eq:N_k} are positive semi-definite.
Therefore, starting from $P_N \succ 0$, the recursion~\eqref{eq:reference_recursion} is well-defined as long as $T_{k+1} \succ 0$ for all $k = 0, \ldots, N-1$.

The recursion~\eqref{eq:reference_recursion} is designed around the condition
\begin{align}\label{eq:stronger:cond}
    \Sigma_k^{1/2} N_k(K_k) \Sigma_k^{1/2} \preceq I.
\end{align}

The following proposition justifies the computation of $K_k^f$ and $P_k$ as per~\eqref{eq:optimal_gains} and~\eqref{eq:riccati_recursion}.
Theorem~\ref{thm:reference_feasibility} then shows that, if~\eqref{eq:stronger:cond} holds at $k=0$, the feasible policy satisfies the tightened terminal constraint $\Sigma_N^f \preceq \tilde{\Sigma}_f$.

\begin{proposition}\label{lem:best_gains_for_condition_c2}
    Let $R \in \pd{m}$ and $P_{k+1} \in \psd{n}$ such that $T_{k+1} \succ 0$.
    Then, with $K_k^f$ and $P_k$ given by~\eqref{eq:optimal_gains} and~\eqref{eq:riccati_recursion}, respectively, the following hold.
    \begin{enumerate}[label=(\roman*), leftmargin=*]
        \item For every $K_k \in \Re^{m\times n}$,
        \begin{equation}\label{eq:N_completion_of_squares}
            N_k(K_k) = P_k + (K_k - K_k^f)\t H_{k+1} (K_k - K_k^f),
        \end{equation}
        
\item 
$N_k(K_k) \succeq P_k$ with equality if and only if $K_k = K_k^f$.
        
        \item 
        For every $\Sigma_k \in \pd{n}$, if 
        \eqref{eq:stronger:cond}
        is satisfied for some $K_k \in \Re^{m\times n}$, then
    $    \Sigma_k^{1/2} N_k(K_k^f) \Sigma_k^{1/2} \preceq I$ 
        is also satisfied, where $K_k^f$ as in~\eqref{eq:optimal_gains}.
    \end{enumerate}
\end{proposition}

\begin{proof}
Expanding~\eqref{eq:N_k} with $F_k = A + BK_k$ yields
    \begin{equation}
    \begin{split}
        N_k(K_k) &= A\t \Pi_{k+1} A + K_k\t B\t \Pi_{k+1} A \\
                 &\quad + A\t \Pi_{k+1} B K_k + K_k\t H_{k+1} K_k.\label{eq:N_k_expanded}
    \end{split}
    \end{equation}
    Rewriting~\eqref{eq:optimal_gains} as $B\t \Pi_{k+1} A = -H_{k+1} K_k^f$, substituting into~\eqref{eq:N_k_expanded} and completing the square, we obtain
    \begin{align*}
        N_k(K_k) &= A\t \Pi_{k+1} A - K_k\t H_{k+1} K_k^f \\
                 &\quad - (K_k^f)\t H_{k+1} K_k + K_k\t H_{k+1} K_k \\
                 &= A\t \Pi_{k+1} A - (K_k^f)\t H_{k+1} K_k^f \\
                 &\quad + (K_k - K_k^f)\t H_{k+1} (K_k - K_k^f) \\
                 &= P_k + (K_k - K_k^f)\t H_{k+1} (K_k - K_k^f),
    \end{align*}
    where the last equality follows from~\eqref{eq:riccati_recursion}, since setting $K_k = K_k^f$ in the second equality yields $N_k(K_k^f) = A\t \Pi_{k+1} A - (K_k^f)\t H_{k+1} K_k^f$.
    This establishes~$(i)$.

\medskip

Statement $(ii)$ follows immediately from $(i)$.

\medskip

To show $(iii)$, multiply the inequality $P_k\preceq N_k(K_k)$ (from $(ii)$) from the left and right by $\Sigma_k^{1/2}$ and apply Lemma~\ref{lem:loewner_transpose_transformation} to obtain $\Sigma_k^{1/2} P_k \Sigma_k^{1/2} \preceq \Sigma_k^{1/2} N_k(K_k) \Sigma_k^{1/2}$.
Assume now that condition \eqref{eq:stronger:cond} holds for some $K_k$, namely, $\Sigma_k^{1/2} N_k(K_k) \Sigma_k^{1/2} \preceq I$.
It follows that 
\begin{align}
    \Sigma_k^{1/2} P_k \Sigma_k^{1/2} \preceq I. \label{eq:pk_nk_i_inequality}
\end{align}
Substituting~\eqref{eq:riccati_recursion} into the left-hand side of~\eqref{eq:pk_nk_i_inequality}, we then have that
$\Sigma_k^{1/2} N_k(K_k^f) \Sigma_k^{1/2} \preceq I$ and thus \eqref{eq:stronger:cond} also holds with $K_k = K_k^f$.
\end{proof}

The next theorem establishes that the feasible policy satisfies the tightened terminal constraint.

\begin{theorem}\label{thm:reference_feasibility}
    Let $R \in \pd{m}$, let $K_k^f$ and $P_k$ be computed by~\eqref{eq:reference_recursion} from $P_N = \tilde{\Sigma}_f^{-1}$, and assume that $T_{k+1} \succ 0$ for all $k = 0, \ldots, N-1$.
    Let $\Sigma_k^f$, $k = 0, \ldots, N$, denote the covariance trajectory generated by~\eqref{eq:covariance_propagation} under the feasible gains $K_k^f$ from $\Sigma_0^f = \Sigma_0$.
    If $\Sigma_0^{1/2} P_0 \Sigma_0^{1/2} \preceq I$, then the following hold.
    \begin{enumerate}[label=(\roman*), leftmargin=*]
        \item $\Sigma_N^f \preceq \tilde{\Sigma}_f \prec \Sigma_f$.
        \item $Y_k^f \Let K_k^f \Sigma_k^f (K_k^f)\t \preceq R^{-1}$ for all $k = 0, \ldots, N-1$.
    \end{enumerate}
\end{theorem}

\begin{proof}
    Throughout this proof, condition~\eqref{eq:stronger:cond} is considered with $\Sigma_k = \Sigma_k^f$ and $K_k = K_k^f$, that is, $(\Sigma_k^f)^{1/2} N_k(K_k^f) (\Sigma_k^f)^{1/2} \preceq I$.
    First, we show by induction that condition~\eqref{eq:stronger:cond} is satisfied for all $k = 0, \ldots, N-1$.
    For $k = 0$, note that
    $(\Sigma_0^f)^{1/2} N_0 (K_0 ^f) (\Sigma_0^f)^{1/2} = \Sigma_0^{1/2} P_0 \Sigma_0^{1/2}$  from~\eqref{eq:riccati_recursion},
    and
    \eqref{eq:stronger:cond} holds for $k=0$
    as a result of the Theorem hypothesis that
    $ \Sigma_0^{1/2} P_0 \Sigma_0^{1/2} \preceq I$.

    Assume now that ~\eqref{eq:stronger:cond} is satisfied for some $k \in \aset[]{0, \ldots, N-2}$, and let $\tilde{F}_k = A + B K_k^f$.
    Since $R \succ 0$, the second term of $N_k(K_k^f)$ in~\eqref{eq:N_k} is positive semi-definite, and thus 
    $\tilde{F}_k\t \Pi_{k+1} \tilde{F}_k \preceq N_k(K_k^f)$.
    Lemma~\ref{lem:loewner_transpose_transformation} and~\eqref{eq:stronger:cond} then yield
    \begin{align}\label{eq:condition_c2_after_T}
        (\Sigma_k^f)^{1/2} \tilde{F}_k\t \Pi_{k+1} \tilde{F}_k (\Sigma_k^f)^{1/2} \preceq I.
    \end{align}
    To show that~\eqref{eq:stronger:cond} holds at time step $k+1$, 
    %
    first notice that,
    by the theorem hypothesis, $T_{k+1} \succ 0$, and therefore $T_{k+1}^{-1/2} \succ 0$.
    Let $V_k \Let (\Sigma_k^f)^{1/2} \tilde{F}_k\t P_{k+1}^{1/2} T_{k+1}^{-1/2}$, which using~\eqref{eq:Pi_def}, \eqref{eq:condition_c2_after_T} yields $V_k V_k\t \preceq I$.
    Lemma~\ref{lem:loewner_order_conjugacy} then implies that $V_k\t V_k \preceq I$.
    Multiplying the last matrix inequality from the left and right by $T_{k+1}^{1/2}$, and using Lemma~\ref{lem:loewner_transpose_transformation}, yields
    \begin{align}\label{eq:condition_c2_before_T}
        P_{k+1}^{1/2} \tilde{F}_k \Sigma_k^f \tilde{F}_k\t P_{k+1}^{1/2} \preceq T_{k+1} = I - P_{k+1}^{1/2} W P_{k+1}^{1/2}.
    \end{align}
    Rearranging~\eqref{eq:condition_c2_before_T} and using
    the fact that  $\Sigma_{k+1}^f = \tilde{F}_k \Sigma_k^f \tilde{F}_k\t + W$ from~\eqref{eq:covariance_propagation}, we obtain
    \begin{align}\label{eq:next_step_bound}
        P_{k+1}^{1/2} \Sigma_{k+1}^f P_{k+1}^{1/2} \preceq I.
    \end{align}
    Lemma~\ref{lem:loewner_order_conjugacy} 
    now yields $(\Sigma_{k+1}^f)^{1/2} P_{k+1} (\Sigma_{k+1}^f)^{1/2} \preceq I$.
    Equation~\eqref{eq:riccati_recursion} now implies that $P_{k+1} = N_{k+1}(K_{k+1}^f)$
and thus, $(\Sigma_{k+1}^f)^{1/2} N_{k+1}(K_{k+1}^f) (\Sigma_{k+1}^f)^{1/2} \preceq I$.
It follows that~\eqref{eq:stronger:cond} is satisfied at $k+1$ and 
the induction is complete.

\medskip
    
    By the induction proof above, we established that~\eqref{eq:stronger:cond}
    is satisfied for all $k = 0, \ldots, N-1$, in particular,
    $ P_{N}^{1/2} \Sigma_{N}^f P_{N}^{1/2} \preceq I$, or
    %
    %
    since $P_N^{1/2} = \tilde{\Sigma}_f^{-1/2}$, that  
    $ \tilde{\Sigma}_f^{-1/2} \Sigma_{N}^f \tilde{\Sigma}_f^{-1/2} \preceq I$.
    Multiplying from the left and the right by $\tilde{\Sigma}_f^{1/2}$, Lemma~\ref{lem:loewner_transpose_transformation} yields $\Sigma_N^f \preceq \tilde{\Sigma}_f = \Sigma_f - \varepsilon I$.
    Since $\eps > 0$, it follows that $\tilde{\Sigma}_f \prec \Sigma_f$, which proves~$(i)$.

\medskip

    To prove~$(ii)$, let $k \in \aset[]{0, \ldots, N-1}$.
    Since $\Pi_{k+1} \succeq 0$, \eqref{eq:N_k} implies that
    $(K_k^f)\t R K_k^f \preceq N_k(K_k^f)$.
    Since 
    $(\Sigma_k^f)^{1/2} N_k(K_k^f)(\Sigma_k^f)^{1/2} \preceq I$ for all $k = 0, \ldots, N-1$, 
    Lemma~\ref{lem:loewner_transpose_transformation} then yields
    \begin{align}\label{eq:control_cov_bound}
        (\Sigma_k^f)^{1/2} (K_k^f)\t R K_k^f (\Sigma_k^f)^{1/2} \preceq I.
    \end{align}
    Applying Lemma~\ref{lem:loewner_order_conjugacy} with $M = (\Sigma_k^f)^{1/2} (K_k^f)\t R^{1/2}$, \eqref{eq:control_cov_bound} yields $R^{1/2} Y_k^f R^{1/2} \preceq I$, and, upon multiplying from the left and right by $R^{-1/2}$, Lemma~\ref{lem:loewner_transpose_transformation} yields $Y_k^f \preceq R^{-1}$.
    This proves~$(ii)$.
\end{proof}

\begin{remark}\label{rem:choice_of_R}
    By Theorem~\ref{thm:reference_feasibility}, $R^{-1}$ is an upper bound on the feedback control covariance $Y_k^f$ of the feasible policy, which suggests choosing $R = \mathrm{diag}(1/\nu_{u,1}^2, \ldots, 1/\nu_{u,m}^2)$, where $\nu_{u,i}$ is the largest acceptable standard deviation of the $i$-th feedback control.
\end{remark}

\section{Numerical Examples}\label{sec:numerical_examples}
In this section, we compare the \(\amocs\) framework against the state-of-the-art (SOTA) covariance steering algorithms \cite{rapakoulias_discrete-time_2023}, \cite{dokania_socx_2026}, henceforth referred to as ``\(\sdp\)",
and ``\(\socx\)", respectively, and demonstrate its effectiveness on two applications of practical interest, namely motion planning for quadrotor landing and maneuver control for spacecraft inspection.
With respect to the CS algorithms used as benchmarks, \cite{rapakoulias_discrete-time_2023} solves the CS SDP using an interior-point solver on a CPU and exploits the same state-feedback control parameterization as \(\amocs\).
On the other hand, \cite{dokania_socx_2026} uses a disturbance-feedback control parameterization and achieves substantial speedup over interior-point, CPU-based solvers by exploiting an ADMM solver implemented on a GPU.
As it is demonstrated by the experiments below, remarkably, \(\amocs\) is \emph{faster} than both \cite{rapakoulias_discrete-time_2023} and \cite{dokania_socx_2026}, with smaller computational hardware requirements, as it does not rely on a GPU.


\subsection{Unconstrained Covariance Steering}
We first consider unconstrained covariance steering problems for random linear systems of the form \eqref{eq:state_dynamics} with increasing state and control dimensions.
In every problem, most of the eigenvalues of $A$ lie outside the unit circle, so that the terminal covariance constraint is nontrivial to satisfy.
A separate network was trained for each problem and evaluated on $20$ randomly sampled boundary conditions $(\mu_0, \Sigma_0, \mu_f, \Sigma_f)$, which do not belong to the training distribution.
The resulting controller is compared against \(\sdp\) and \(\socx\), using $5{,}000$ Monte-Carlo simulations for each test problem.

All comparisons were performed on a laptop with an AMD Ryzen 7 5800-H processor with a maximum clock frequency of $4.4$~GHz, $32$~GB of RAM, and an NVIDIA RTX 3060 GPU.
The \(\amocs\) framework was implemented in PyTorch \cite{paszke_pytorch_2019}, \(\sdp\) was implemented using CVXPY \cite{diamond2016cvxpy} and MOSEK \cite{mosek}, and \(\socx\) was implemented in JAX \cite{jax2018github}.
Our implementation of \(\socx\) was verified by reproducing the experiments in \cite{dokania_socx_2026} and confirming that the same number of ADMM iterations were required to converge to the tolerance reported in \cite{dokania_socx_2026}.

\begin{figure}[ht]
    \centering
    \includegraphics[width=1.0\columnwidth]{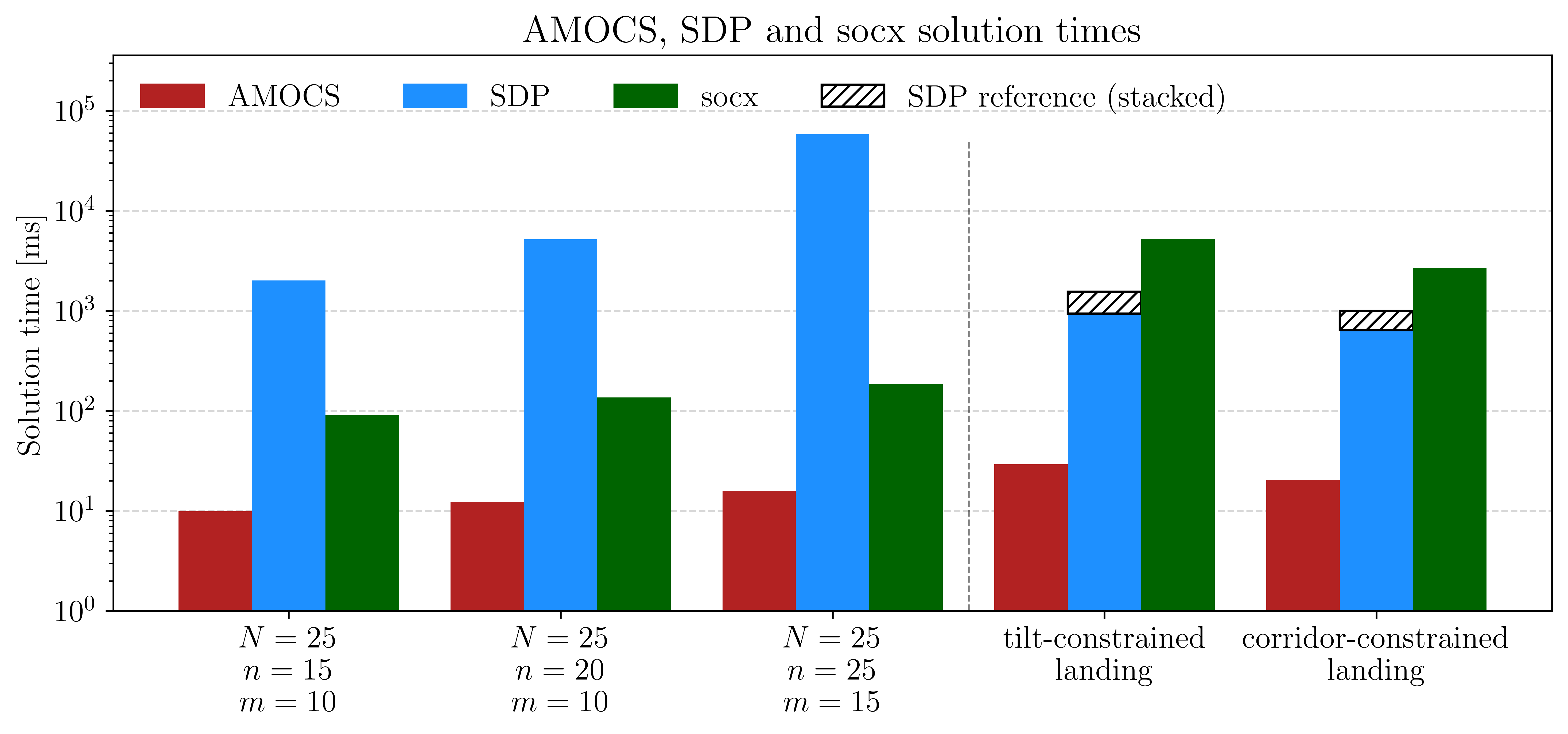}
    \caption{Solution times of the \(\amocs\), \(\sdp\), and \(\socx\) algorithms.}
    \label{fig:solve_times}
\end{figure}

We compare \(\amocs\), \(\sdp\), and \(\socx\) in terms of the solution time, averaged over the test problems, and the achieved cost, averaged over the Monte-Carlo trajectories and the test problems.
The \(\amocs\) solution time is the time of the full forward pass of the model, including the mixing layer and the mean QP, while solution time for \(\sdp\) and \(\socx\) excludes potential problem compilation steps and only includes the pure solver run time.
In our tests, \(\amocs\) solved every problem, and its predicted policy satisfied $\Sigma_N \preceq \Sigma_f$ in every case without any correction by the mixing layer.
The mean solution times are presented in Figure~\ref{fig:solve_times} for increasing problem size along the first three entries of the x-axis, while Table~\ref{tab:unconstrained_comparison} summarizes the mean and range of the cost difference, the mean solution times with their standard deviations, and the average speed-up achieved by \(\amocs\).
The cost difference in Table~\ref{tab:unconstrained_comparison} is computed as $100\% (J_{\amocs} - J_{\mathrm{other}})/J_{\mathrm{other}}$.

We observe only a small cost difference between \(\amocs\) and the other algorithms, which demonstrates that the neural network effectively learned how to solve the covariance steering problem optimally.
For the smallest problem, \(\amocs\) offers an average $203\times$ speed-up over \(\sdp\), rising to $3{,}660\times$ for the largest problem.
The speed-up against \(\socx\) is more modest in these unconstrained examples, ranging from $9.1\times$ to $11.6\times$.
However, one should be reminded that \(\socx\) relies on a GPU to achieve the observed speed-up, while \(\amocs\) runs on a CPU.

\begin{table*}[t]
    \centering
    \caption{\(\amocs\) vs SOTA CS algorithms on a random dynamical system.}
    \label{tab:unconstrained_comparison}
    \small
    \setlength{\tabcolsep}{2pt}
    \begin{tabular}{lcccccccc}
        \toprule
        \multirow{2}{*}{Problem} & \multirow{2}{*}{$\{n,m,N\}$} & \multicolumn{2}{c}{Cost difference [\%]} & \multicolumn{3}{c}{Solve time} & \multicolumn{2}{c}{Speed-up} \\
        \cmidrule(lr){3-4} \cmidrule(lr){5-7} \cmidrule(lr){8-9}
        & & vs \(\sdp\) & vs \(\socx\) & \(\amocs\) [ms] & \(\sdp\) [s] & \(\socx\) [ms] & vs \(\sdp\) & vs \(\socx\) \\
        \midrule
        P1 & $\{15, 10, 25\}$ & $0.43$ $[0.30, 0.66]$ & $-0.31$ $[-0.60, 0.01]$ & $9.9 \pm 0.8$ & $2.0 \pm 0.1$ & $90.2 \pm 2.8$ & $203\times$ & $9.1\times$ \\
        P2 & $\{20, 10, 25\}$ & $0.33$ $[0.25, 0.44]$ & $-0.39$ $[-0.80, 0.05]$ & $12.3 \pm 0.6$ & $5.2 \pm 0.6$ & $136.1 \pm 2.8$ & $423\times$ & $11.1\times$ \\
        P3 & $\{25, 15, 25\}$ & $0.41$ $[0.31, 0.52]$ & $-0.20$ $[-0.41, 0.08]$ & $15.9 \pm 0.7$ & $58.1 \pm 11.1$ & $184.3 \pm 3.9$ & $3{,}660\times$ & $11.6\times$ \\
        \bottomrule
    \end{tabular}
\end{table*}

\subsection{Quadrotor Landing}\label{sec:quadrotor_landing}
We next apply the \(\amocs\) framework to path planning for quadrotor landing.
In this application, a fast solution of the covariance steering problem is crucial, because the mean and covariance of the landing zone, as well as obstacles near it, can change during run time, and thus, the planner has to run online.
We consider two scenarios, namely, landing under tilt constraints and landing through a narrow corridor.

\subsubsection{Dynamics and disturbances}
The landing maneuver is planned in the differentially flat coordinates of the quadrotor \cite{mellinger_minimum_2011}, with the yaw angle fixed to zero.
The state $x \Let [p\t, v\t, a\t]\t \in \Re^{9}$ contains the position $p \Let [X, Y, Z]\t$, the velocity $v \Let [v_X, v_Y, v_Z]\t$, and the acceleration $a = [a_X, a_Y, a_Z]\t$ of the vehicle, and the input $u \Let [j_X, j_Y, j_Z]\t \in \Re^3$ is the jerk.
The continuous-time dynamics are a triple integrator along each axis, written as $\dot{x} = A_cx + B_cu + w$ with
\begin{align}\label{eq:quadrotor_flat_dynamics}
    A_c \Let \begin{bmatrix}
        0 & I_3 & 0\\
        0 & 0 & I_3\\
        0 & 0 & 0
    \end{bmatrix},\quad B_c \Let \begin{bmatrix}
        0 \\ 0 \\ I_3
    \end{bmatrix},\quad w \Let \begin{bmatrix}
        0\\ w_v\\ w_a
    \end{bmatrix},
\end{align}
where the disturbance $w_v$ models external accelerations, such as wind gusts, and $w_a$ models the errors of the low-level controller in realizing the commanded thrust vector.
Both disturbances are modeled as zero-mean Gaussian white noise processes with power spectral density $Q_c = \mathrm{diag}(0.15^2, 0.15^2, 0.10^2, 0.30^2, 0.30^2, 0.15^2)$, measured in (m/s$^2$)$^2$/Hz for $w_v$ and in (m/s$^3$)$^2$/Hz for $w_a$.
Discretizing the dynamics using a zero-order hold with $\Delta t = 0.1$~s yields the discrete-time model
\begin{align*}
    A \Let \begin{bmatrix}
        I_3 & \Delta t I_3 & \tfrac{\Delta t^2}{2} I_3 \\
        0 & I_3 & \Delta t I_3 \\
        0 & 0 & I_3
    \end{bmatrix}, \quad
    B \Let \begin{bmatrix}
        \tfrac{\Delta t^3}{6} I_3 \\ \tfrac{\Delta t^2}{2} I_3 \\ \Delta t I_3
    \end{bmatrix}, \notag\\
  DD\t = \int_0^{\Delta t} e^{A_c s} G Q_c G\t e^{A_c\t s} \, \mathrm{d} s,~~~~~
\end{align*}
where $A_c$ is the continuous-time state matrix of~\eqref{eq:quadrotor_flat_dynamics}, $G = [0, I_6]\t$ maps $[w_v\t, w_a\t]\t$ to the velocity and acceleration rows, and the integral is computed using Van Loan's method \cite{vanloan1978exponential}.
The steering horizon is $N = 70$ steps ($7$~s).

\subsubsection{State and control constraints}

For both landing scenarios, we impose constraints directly on the magnitude of the velocity and of the jerk input.
Moreover, we constrain the thrust and the roll and pitch angles indirectly, through constraints on the acceleration state.
For the corridor scenario, additional constraints are imposed on the position.
All constraints are imposed as chance constraints.
At every time step, the velocity, acceleration, and jerk constraints are given by
\begin{subequations}\label{eq:quadrotor_constraints}
\begin{align}
    &|v_X| \le v_{X,\max}, \quad |v_Y| \le v_{Y,\max}, \quad |v_Z| \le v_{Z,\max}, \\
    &-a_{\mathrm{low}} \le a_Z \le a_{\mathrm{high}}, \\
    &|a_X| \le \tan(\theta_{\max}) (a_Z + g), \notag\\
    &|a_Y| \le \tan(\phi_{\max}) (a_Z + g), \label{eq:quadrotor_tilt_constraints}\\
    &|j_X| \le j_{X,\max}, \quad |j_Y| \le j_{Y,\max}, \quad |j_Z| \le j_{Z,\max},
\end{align}
\end{subequations}
where $\theta_{\max}$ and $\phi_{\max}$ denote the maximum pitch and roll angles, respectively, and $g$ is the gravitational acceleration.
For a vehicle of mass $M$, the bounds on $a_Z$ keep the total thrust between $M(g - a_{\mathrm{low}})$ and $M (g + a_{\mathrm{high}}) (1 + \tan^2\theta_{\max} + \tan^2\phi_{\max})^{1/2}$, while the jerk bounds limit the body rates and the rate of change of the thrust.
Note that the pitch angle bound in~\eqref{eq:quadrotor_tilt_constraints} is exact, while the roll angle bound is conservative, because, for Z-Y-X Euler angles and zero yaw, it holds that $\tan\theta = a_X / (a_Z + g)$ and $|\tan\phi| \le |a_Y| / (a_Z + g)$.

\subsubsection{Training problems}

The training distribution of the boundary conditions and of the constraint parameters is summarized in Table~\ref{tab:quadrotor_setup}.
The components of $\mu_0$ and the standard deviations of $\Sigma_0, \Sigma_f$ are sampled uniformly from the ranges in  Table~\ref{tab:quadrotor_setup}, and the range of the terminal standard deviations is strictly smaller than that of the initial ones.
The limits in~\eqref{eq:quadrotor_constraints} are sampled once per problem and are the same for all time steps, while the risk of each constraint is sampled uniformly from $[0.01, 0.1]$.

To enable the network to handle position constraints, such as the corridor of Section~\ref{sec:quadrotor_corridor}, half of the training problems also include constraints on the position.
These are imposed either as pairs of half-spaces of the form
\begin{align*}\label{eq:quadrotor_position_constraints}
    \beta_{p,\mathrm{low}} \le \alpha_p\t p_k \le \beta_{p,\mathrm{high}},
\end{align*}
enforced over a range of time steps $k = k_{\mathrm{in}}, \ldots, k_{\mathrm{out}}$, or as single half-spaces $\alpha_p\t p \le \beta_p$ enforced at a single time step.
Since the training problems are generated randomly, the constraint bounds and the times at which the constraints are imposed were chosen such that only a few of the generated problems are infeasible.

\begin{table*}[t]
    \centering
    \caption{Boundary conditions and constraint parameters of the quadrotor landing problems.}
    \label{tab:quadrotor_setup}
    \footnotesize
    \setlength{\tabcolsep}{4pt}
    \begin{tabular}{llccc}
        \toprule
        & & Training & Landing test & Corridor test \\
        \midrule
        \multirow{6}{*}{Initial mean}
        & $|X_0|, |Y_0|$ [m] & $\pm[0, 2]$ & $\pm[2, 3]$ & $\pm[1.8, 2.5]$ \\
        & $Z_0$ [m] & $[1, 3]$ & $[1, 3]$ & $[2, 2.5]$ \\
        & $|v_{X,0}|, |v_{Y,0}|$ [m/s] & $\pm[0, 0.3]$ & $\pm[0.3, 0.6]$ & $\pm[0, 0.3]$ \\
        & $|v_{Z,0}|$ [m/s] & $\pm[0, 0.2]$ & $\pm[0.2, 0.4]$ & $\pm[0, 0.2]$ \\
        & $|a_{X,0}|, |a_{Y,0}|$ [m/s$^2$] & $\pm[0, 0.3]$ & $\pm[0, 0.3]$ & $\pm[0, 0.3]$ \\
        & $|a_{Z,0}|$ [m/s$^2$] & $\pm[0, 0.2]$ & $\pm[0, 0.2]$ & $\pm[0, 0.2]$ \\
        \midrule
        \multirow{6}{*}{\makecell[l]{Initial\\std}}
        & $\sigma_X, \sigma_Y$ [m] & $[0.30, 0.50]$ & $[0.50, 0.75]$ & $[0.15, 0.25]$ \\
        & $\sigma_Z$ [m] & $[0.15, 0.25]$ & $[0.25, 0.375]$ & $[0.075, 0.125]$ \\
        & $\sigma_{v_X}, \sigma_{v_Y}$ [m/s] & $[0.17, 0.25]$ & $[0.25, 0.375]$ & $[0.17, 0.25]$ \\
        & $\sigma_{v_Z}$ [m/s] & $[0.10, 0.18]$ & $[0.18, 0.27]$ & $[0.10, 0.18]$ \\
        & $\sigma_{a_X}, \sigma_{a_Y}$ [m/s$^2$] & $[0.30, 0.40]$ & $[0.40, 0.60]$ & $[0.30, 0.40]$ \\
        & $\sigma_{a_Z}$ [m/s$^2$] & $[0.20, 0.25]$ & $[0.25, 0.375]$ & $[0.20, 0.25]$ \\
        \midrule
        \multirow{6}{*}{\makecell[l]{Terminal\\std}}
        & $\sigma_X, \sigma_Y$ [m] & $[0.081, 0.120]$ & $0.100$ & $0.100$ \\
        & $\sigma_Z$ [m] & $[0.039, 0.057]$ & $0.048$ & $0.048$ \\
        & $\sigma_{v_X}, \sigma_{v_Y}$ [m/s] & $[0.094, 0.138]$ & $0.116$ & $0.116$ \\
        & $\sigma_{v_Z}$ [m/s] & $[0.054, 0.080]$ & $0.067$ & $0.067$ \\
        & $\sigma_{a_X}, \sigma_{a_Y}$ [m/s$^2$] & $[0.188, 0.277]$ & $0.233$ & $0.233$ \\
        & $\sigma_{a_Z}$ [m/s$^2$] & $[0.127, 0.187]$ & $0.157$ & $0.157$ \\
        \midrule
        \multirow{8}{*}{Constraints}
        & $v_{X,\max}, v_{Y,\max}$ [m/s] & $[1, 2]$ & $1.5$ & $1.5$ \\
        & $v_{Z,\max}$ [m/s] & $[0.75, 1.25]$ & $1.0$ & $1.0$ \\
        & $a_{\mathrm{high}}, a_{\mathrm{low}}$ [m/s$^2$] & $[2, 4]$ & $3.0$ & $3.0$ \\
        & $\theta_{\max}, \phi_{\max}$ [deg] & $[8, 15]$ & $11.5$ & $11.5$ \\
        & $j_{X,\max}, j_{Y,\max}$ [m/s$^3$] & $[6, 12]$ & $9$ & $9$ \\
        & $j_{Z,\max}$ [m/s$^3$] & $[4, 8]$ & $6$ & $6$ \\
        & Risk $\varepsilon_x, \varepsilon_u$ & $[0.01, 0.1]$ & $0.05$ & $0.05$ \\
        \bottomrule
    \end{tabular}
\end{table*}

\subsubsection{Landing with tilt constraints}

We evaluate the trained network on a random problem outside the training distribution, sampled from the ranges given in Table~\ref{tab:quadrotor_setup}.
The target standard deviations and the limits in~\eqref{eq:quadrotor_constraints} are fixed to the midpoints of their training ranges, the risk of every constraint is $\varepsilon = 0.05$, and no position constraints are imposed.

\begin{figure*}[t]
    \centering
    \includegraphics[width=0.7\textwidth]{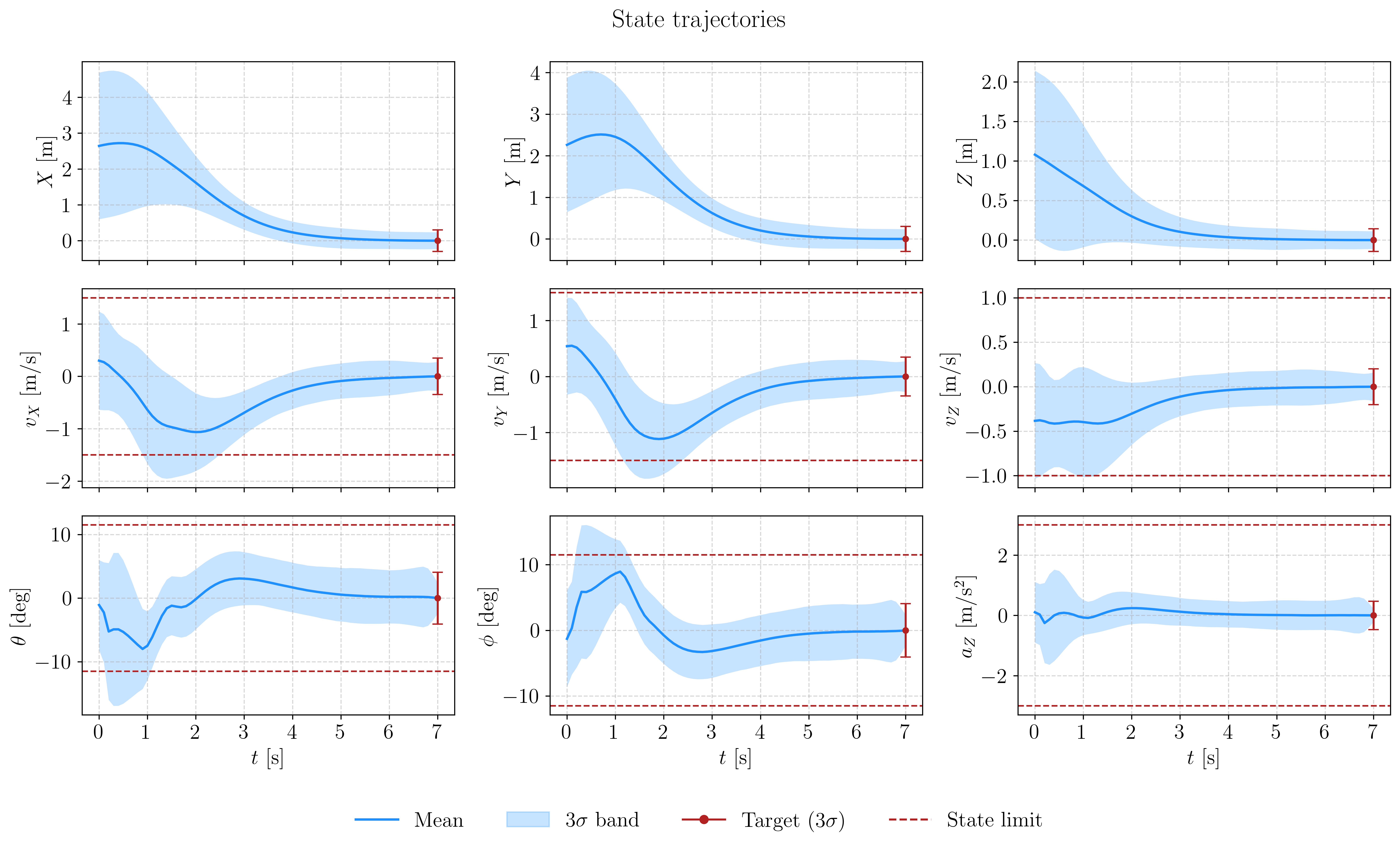}
    \caption{Attitude-constrained landing - position and attitude states.}
    \label{fig:quadrotor_states}
\end{figure*}

We compare \(\amocs\) against \(\sdp\) and \(\socx\) in terms of the solution time, the achieved cost, and the constraint violation.
For \(\sdp\), the chance constraints were linearized around the solution of the unconstrained covariance steering problem.
All policies were evaluated on $10{,}000$ Monte-Carlo simulations.
Figure~\ref{fig:quadrotor_states} presents the position and attitude state trajectories.
The terminal distribution lies inside the target, and the mixing weight is $\gamma = 1$, i.e., the predicted policy satisfies $\Sigma_N \preceq \Sigma_f$ without any correction.
To evaluate constraint violations, we compute the empirical violation probability of each constraint as the fraction of samples with $\alpha_x\t x_k > \beta_x$ (and similarly for the input constraints).
A constraint is considered to have been violated if its empirical violation probability exceeds the risk $\varepsilon_x$ (or $\varepsilon_u$).

Table~\ref{tab:quadrotor_comparison} provides a quantitative comparison between \(\amocs\) and the alternative algorithms, while Figure~\ref{fig:solve_times} presents the average solution times.
We notice that the cost of the \(\amocs\) policy is close to that of \(\sdp\) and \(\socx\), while the solution time is reduced significantly, with the reduction being even more prominent if the reference generation time of \(\sdp\) is included.
Additionally, the tight constraints imposed in the quadrotor landing scenarios required substantially more iterations for the ADMM algorithm in \(\socx\) to converge, which explains the increased run time reported in Table~\ref{tab:quadrotor_comparison}.
An ADMM tolerance of $1\times10^{-5}$ was used for \(\socx\), which is consistent with the tolerances used in \cite{dokania_socx_2026}.
With a larger ADMM tolerance, the \(\socx\) algorithm converges faster, albeit at the expense of constraint violation.
In order to match the computation time of \(\amocs\), the ADMM tolerance in \(\socx\) had to be increased to $10^{-1}$, at which point the solution is of very poor quality.
This demonstrates a notable advantage of \(\amocs\) over iterative methods, namely that \(\amocs\) does not introduce a finite-iteration convergence versus solution time tradeoff.
Finally, the small, nonzero number of reported constraint violations is attributed to the finite-sample computation of the empirical violation probability.


\subsubsection{Landing through a corridor}\label{sec:quadrotor_corridor}

To test \(\amocs\) on a maneuver with more demanding constraints, we added a horizontal corridor on the way to the landing zone.
Let $p_{xy} = [X, Y]\t$ denote the horizontal position, let $h = -p_{xy,0} / \|p_{xy,0}\|$ be the horizontal unit vector pointing from the initial mean position $p_{xy,0}$ to the origin, and let
\begin{align*}
    s_k = h\t (p_{xy,k} - p_{xy,0}),
\end{align*}
denote the progress of the vehicle along this direction at time step $k$.
Since $h$ and $p_{xy,0}$ are fixed, $s_k$ is an affine function of the state $x_k$.
The corridor occupies the section $s \in [s_{\mathrm{in}}, s_{\mathrm{out}}]$ between two vertical planes perpendicular to the path and is unbounded in the lateral direction.
Inside the corridor, the altitude must remain between a lower and an upper bound, $Z \in [z_{\mathrm{low}}, z_{\mathrm{high}}]$.
Avoiding the forbidden part of the section is a non-convex constraint, since, at every time step, the vehicle must either lie outside the section, i.e., $s_k < s_{\mathrm{in}}$ or $s_k > s_{\mathrm{out}}$, or inside it with $Z_k \in [z_{\mathrm{low}}, z_{\mathrm{high}}]$.
To obtain convex constraints, we fix in advance the time window $k_{\mathrm{in}}, \ldots, k_{\mathrm{out}}$ during which the vehicle is allowed to be inside the section.
Before this window the vehicle must not have reached the section, after it the vehicle must have left the section, and during the window its altitude must remain within the corridor bounds, that is,
\begin{subequations}\label{eq:quadrotor_corridor_constraints}
\begin{align*}
    &s_k \le s_{\mathrm{in}}, && k < k_{\mathrm{in}}, \\
    &z_{\mathrm{low}} \le Z_k \le z_{\mathrm{high}}, && k_{\mathrm{in}} \le k \le k_{\mathrm{out}}, \\
    &s_k \ge s_{\mathrm{out}}, && k > k_{\mathrm{out}},
\end{align*}
\end{subequations}
each imposed as a chance constraint with risk $\varepsilon_x = 0.05$.

\begin{figure}[ht]
    \centering
    \includegraphics[width=0.85\columnwidth]{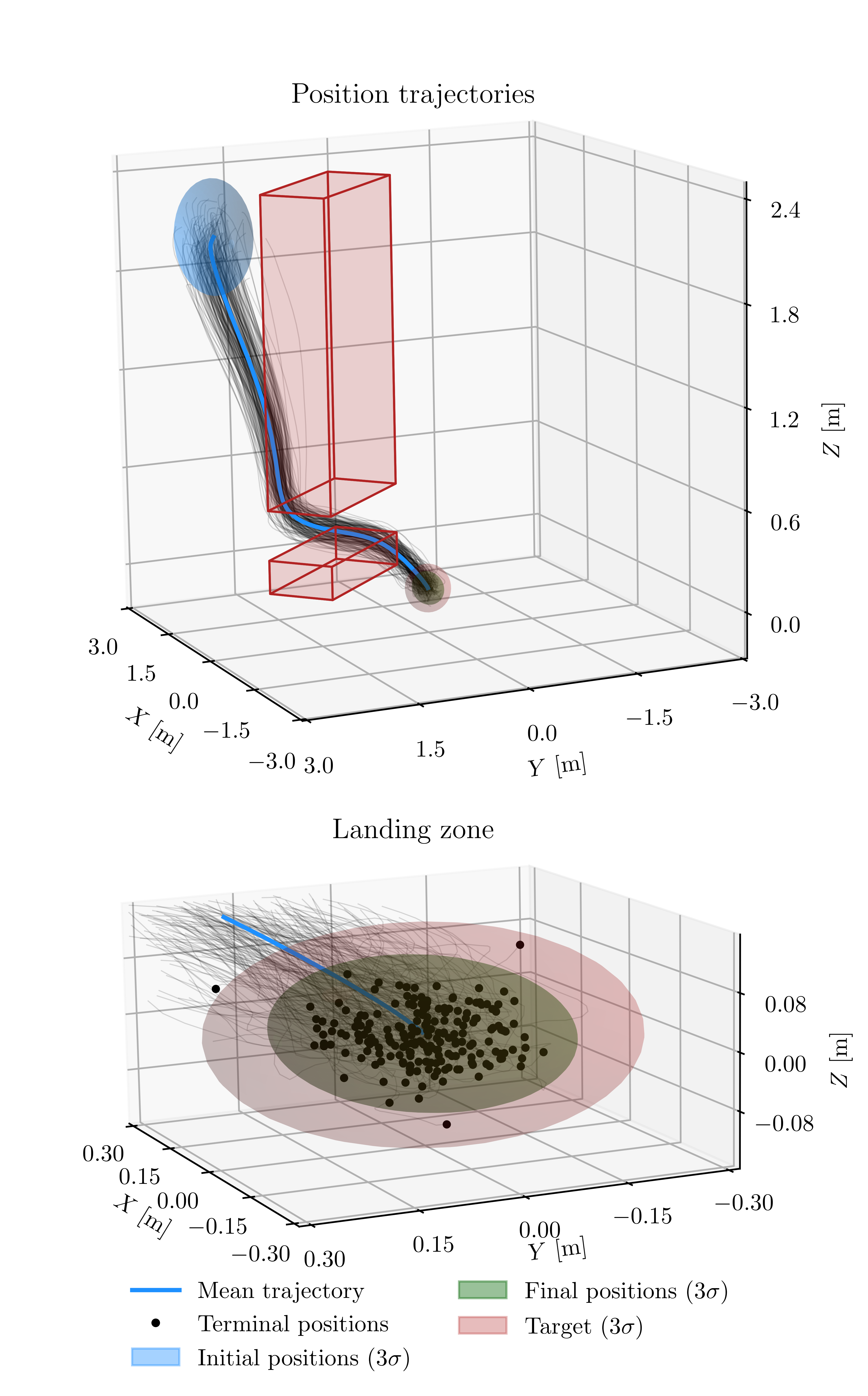}
    \caption{Corridor-constrained landing - 3D position trajectories and landing zone.}
    \label{fig:quadrotor_corridor_position}
\end{figure}

\begin{figure*}[t]
    \centering
    \includegraphics[width=0.85\textwidth]{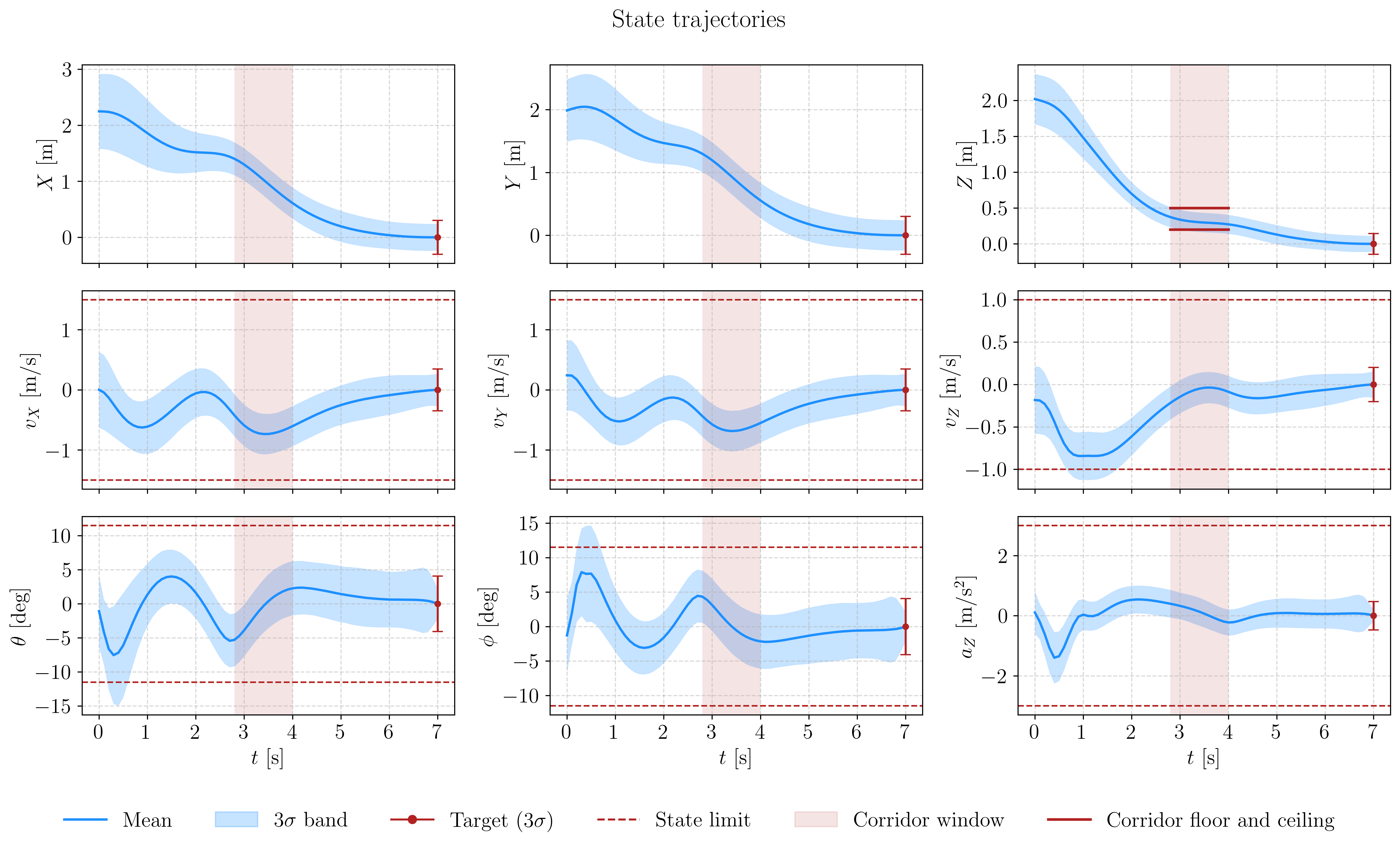}
    \caption{Corridor-constrained landing - position and attitude states}
    \label{fig:quadrotor_corridor_states}
\end{figure*}

\begin{figure}[ht]
    \centering
    \includegraphics[width=1.0\columnwidth]{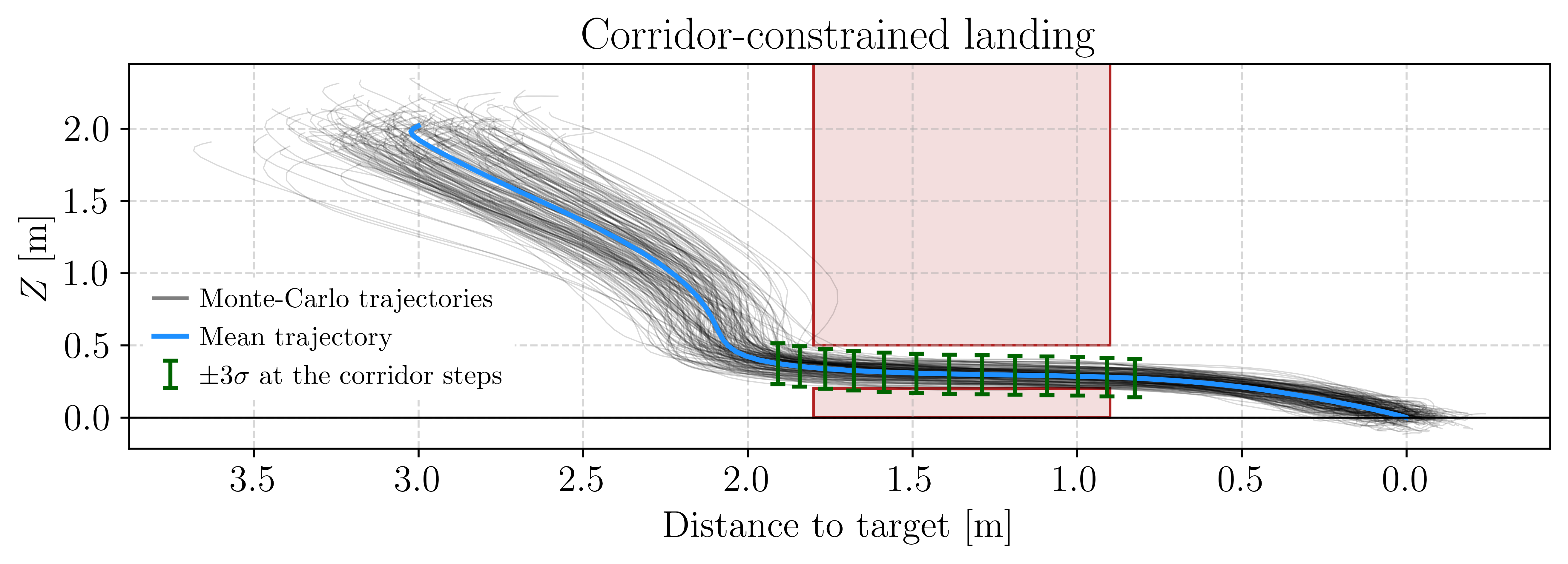}
    \caption{Corridor-constrained landing - section view.}
    \label{fig:quadrotor_corridor}
\end{figure}

The initial mean position of the quadrotor lies in $|X_0|, |Y_0| \in [1.8, 2.5]$~m and $Z_0 \in [2, 2.5]$~m, and the standard deviations of the initial position are half of those used in training, so that the corridor constraints are feasible.
The remaining components of the initial mean and the remaining standard deviations are sampled from the training ranges, while the target covariance, the limits in~\eqref{eq:quadrotor_constraints}, and the risks are the same as in the first scenario (see Table~\ref{tab:quadrotor_setup}).
The corridor covers the fraction $s / L \in [0.4, 0.7]$ of the path, where $L = \|p_{xy,0}\|$ is the horizontal distance from the initial mean position to the origin.
For the considered problem, $L = 3$~m, the corridor spans $s \in [1.2, 2.1]$~m with $Z \in [0.2, 0.5]$~m, and the time window is $k = 28, \ldots, 40$.
Figures~\ref{fig:quadrotor_corridor_position} and~\ref{fig:quadrotor_corridor} present the Monte-Carlo trajectories under the \(\amocs\) policy, while Figure~\ref{fig:quadrotor_corridor_states} presents the position and attitude state trajectories.
The shaded red zone in Figure~\ref{fig:quadrotor_corridor_states} denotes the time window over which the corridor constraints were imposed.
We notice that the quadrotor flies through the corridor and lands inside the landing zone, again with $\gamma = 1$, which demonstrates that the network has been trained well enough to predict feedback gains that satisfy the terminal constraint $\Sigma_N \preceq \Sigma_f$ without relying on the Terminal Covariance Layer during runtime.
A quantitative comparison of the tested algorithms is presented in Table~\ref{tab:quadrotor_comparison}, where we notice that \(\amocs\) achieves comparable cost with \(\sdp\) and \(\socx\), but with a much faster solution time.
As in the tilt-constrained quadrotor landing case, convergence of the ADMM algorithm in \(\socx\) is hindered by the tight constraints.
An ADMM tolerance of $1\times 10^{-5}$ was used, while a tolerance of around $1\times 10^{-1}$ results in similar run times with \(\amocs\), yet with a deteriorated solution which does not respect the chance constraints.
Lastly, we observe minimal violation of the chance constraints, which is attributed to the finite-sample approximation of the empirical violation probability.%

\begin{table*}[t]
    \centering
    \caption{Quantitative comparison of \(\amocs\), \(\sdp\), and \(\socx\) on the quadrotor landing examples.}
    \label{tab:quadrotor_comparison}
    \footnotesize
    \setlength{\tabcolsep}{2.5pt}
    \begin{tabular}{llcccccc}
        \toprule
        & & \multicolumn{3}{c}{Tilt-Constrained} & \multicolumn{3}{c}{Corridor-Constrained} \\
        \cmidrule(lr){3-5} \cmidrule(lr){6-8}
        & & \(\amocs\) & \(\sdp\) & \(\socx\) & \(\amocs\) & \(\sdp\) & \(\socx\) \\
        \midrule
        Cost $J$ & & $144.18$ & $140.95$ & $140.95$ & $70.76$ & $67.24$ & $67.24$ \\
        \midrule
        Violated chance & state & $9/828$ & $11/828$ & $12/828$ & $3/910$ & $3/910$ & $3/910$ \\
        constraints & input & $3/420$ & $3/420$ & $3/420$ & $3/420$ & $3/420$ & $3/420$ \\
        \midrule
        Runtime [ms] & solution only & $19$ & $519$ & $5{,}111$ & $23$ & $581$ & $2{,}614$ \\
        & reference generation & -- & $391$ & -- & -- & $306$ & -- \\
        \midrule
        ADMM iterations & & -- & -- & $1{,}963$ & -- & -- & $952$ \\
        \bottomrule
    \end{tabular}
\end{table*}

\subsection{Spacecraft Inspection}
Finally, we demonstrate the \(\amocs\) framework on a spacecraft inspection scenario.
We consider a target and an inspector spacecraft in circular Low Earth Orbit (LEO).
The initial position and velocity of the inspector relative to the target are Gaussian random variables.
The goal of the inspector is to transition to a relative position-velocity state that puts it into a bounded, passively safe motion around the target.
In this application, covariance steering ensures that the initial uncertainty does not grow unbounded over the maneuver horizon and guarantees, with high probability, that the inspector remains outside a keep-out zone (KOZ) around the target while transitioning to the desired relative state.

\subsubsection{Dynamics and disturbances}
The relative motion is expressed in the Local-Vertical Local-Horizontal (LVLH) frame of the target, whose $X$, $Y$, and $Z$ axes are along the radial, along-track, and cross-track directions of the orbital motion, respectively.
The state and control vectors of the continuous-time dynamics are given by
$
  x \Let [\,p\t,\ v\t]\t =  [\,X,\ Y,\ Z,\ \dot X,\ \dot Y,\ \dot Z\,]\t \in \Re^6$ and 
$
  u \Let [\,a_X,\ a_Y,\ a_Z\,]\t \in \Re^3$,
where $p$ and $v$ are the inspector's position and velocity in the target's LVLH frame, and $u$ is the inspector's thrust acceleration.
The Hill--Clohessy--Wiltshire (HCW) equations \cite{clohessy1960terminal} with additive white-noise accelerations are given by
\begin{subequations}\label{eq:hcw_equations_continuous}
\begin{align}
  \ddot X &= 3n^2 X + 2n\dot Y + a_X + w_X, \\
  \ddot Y &= -2n\dot X + a_Y + w_Y, \\
  \ddot Z &= -n^2 Z + a_Z + w_Z,
\end{align}
\end{subequations}
which can be written in the form $\dot{x} = A_c x + B_c u + w$, where
\begin{equation*}
\begin{split}
  A_c &\Let \begin{bmatrix} 0_{3\times 3} & I_3 \\ \Omega_1 & \Omega_2 \end{bmatrix},\quad B_c \Let \begin{bmatrix}0_{3\times3}\\\ I_3 \end{bmatrix},\\
  \Omega_1 &\Let \begin{bmatrix} 3n^2 & 0 & 0 \\ 0 & 0 & 0 \\ 0 & 0 & -n^2 \end{bmatrix},\quad
  \Omega_2 \Let \begin{bmatrix} 0 & 2n & 0 \\ -2n & 0 & 0 \\ 0 & 0 & 0 \end{bmatrix},
\end{split}
\end{equation*}
where $n$ is the mean motion of the target spacecraft.
The target is in a circular orbit at an altitude of $500$~km, which corresponds to a mean motion of $n = 1.1068 \times 10^{-3}$~rad/s.
The noise $w(t) \in \Re^3$ is a zero-mean Gaussian white noise process with power spectral density $Q_c \Let q^2 I_3$, where $q = 5\times 10^{-5}$~(m/s$^2$)/$\sqrt{\mathrm{Hz}}$, and models thruster execution errors.

The dynamics are discretized using a zero-order hold with $\Delta t = 10$~s, which yields
\begin{align*}
  x_{k+1} = A x_k + B u_k + D w_k, \qquad w_k \sim \mathcal{N}(0, I_6),
\end{align*}
where,
\begin{align*}
    A = e^{A_c \Delta t},\quad B = \int_0^{\Delta t} e^{A_c s} B_c\, \mathrm{d} s , \notag\\
    DD\t = \int_0^{\Delta t} e^{A_c \tau} B_c Q_c B_c\t e^{A_c\t \tau} \, \mathrm{d} \tau,
\end{align*}
and the integral is computed using Van Loan's method~\cite{vanloan1978exponential}.
A horizon of $N = 60$ steps is used, which corresponds to approximately $0.1$ orbital periods.

\subsubsection{State and control constraints}
At every time step $k = 1, \ldots, N-1$, we impose half-space chance constraints on the position and the thrust of the inspector.
During training, random half-space constraints are imposed on the position, while ensuring that the network does not encounter the particular KOZ constraints used in the test scenarios.
The KOZ constraints enforced during testing are expressed as $\Vert p_k \Vert \ge R$, where $R$ is the desired safety distance from the target.
This constraint is non-convex, and thus, we use a conservative convex approximation, namely, the half-space tangent to the sphere along a reference direction \cite{nugent2026cislunar}, given by
\begin{align}\label{eq:koz_halfspaces}
    \eta_k\t p_k \ge R, \qquad \eta_k \Let p^{\mathrm{ref}}_k / \|p^{\mathrm{ref}}_k\|,
\end{align}
where $p_k^{\mathrm{ref}}$ is the position along a reference trajectory.
The reference trajectory can be computed by solving the unconstrained problem, and the convex approximation can then be refined successively.
This procedure, commonly referred to as \emph{successive convexification}, is widely used in aerospace optimal control problems \cite{liu2017convex} and highlights the need for a fast covariance steering solver in such applications.

Each component of the thrust acceleration is bounded as $|u_X|, |u_Y|, |u_Z| \le a_{\max}$.
For a $50$~kg inspector spacecraft, the bounds $a_{\max} \in [2, 4]$~mm/s$^2$ correspond to a thrust of $0.1$--$0.2$~N per axis.

\subsubsection{Training problems}

All problems steer the inspector from an initial distribution $\mathcal{N}(\mu_i, \Sigma_i)$ to a terminal distribution $\mathcal{N}(\mu_f, \Sigma_f)$, where the covariances $\Sigma_i, \Sigma_f$ are diagonal.
The boundary conditions and the constraint parameters are sampled uniformly from the ranges shown in Table~\ref{tab:inspection_setup}.
The direction of the terminal mean position $p_f$ is obtained by rotating the direction of $p_i$ by the transfer angle $\theta$ about a random axis perpendicular to it.
We require the terminal mean to be a drift-free state of~\eqref{eq:hcw_equations_continuous}; therefore, we select $v_{Y,f} = -2n  X_f$, so that the inspector remains on a bounded elliptical orbit around the target without thrust after the transfer~\cite{clohessy1960terminal}.
At each time step, a position constraint is imposed as a half-space tangent to a nominal mean trajectory.
Any procedure for constructing the position constraints may be used, as long as it yields a large number of active constraints, so that the network learns how to handle them, and a small number of infeasible problems.

\begin{table}[ht]
    \centering
    \caption{Boundary conditions and constraint parameters for the satellite inspection problem.}
    \label{tab:inspection_setup}
    \footnotesize
    \setlength{\tabcolsep}{3pt}
    \begin{tabular}{llcc}
        \toprule
        & & Training & Test \\
        \midrule
        \multirow{3}{*}{\makecell[l]{Initial\\mean}}
        & $\|p_i\|$ [m] & $[30, 60]$ & $75$ \\
        & $p_i / \|p_i\|$ & \makecell{random\\unit vector} & \makecell{$[0.74, 0.53,$\\$-0.42]$} \\
        & $v_{X,i}, v_{Y,i}, v_{Z,i}$ [m/s] & $[-0.05, 0.05]$ & $-0.07$, $0.06$, $0.03$ \\
        \midrule
        \multirow{4}{*}{\makecell[l]{Terminal\\mean}}
        & $\|p_f\|$ [m] & $[20, 40]$ & $30$ \\
        & $\theta$ [deg] & $[60, 170]$ & $160$ \\
        & $v_{X,f}, v_{Z,f}$ [mm/s] & $[-5, 5]$ & $2$, $-2$ \\
        & $v_{Y,f}$ & $-2n X_f$ & $-2n X_f$ \\
        \midrule
        \multirow{2}{*}{\makecell[l]{Initial\\std}}
        & $\sigma_X, \sigma_Y, \sigma_Z$ [m] & $[0.5, 1.5]$ & $0.625$ \\
        & $\sigma_{v_X}, \sigma_{v_Y}, \sigma_{v_Z}$ [mm/s] & $[2, 5]$ & $2$ \\
        \midrule
        \multirow{2}{*}{\makecell[l]{Terminal\\std}}
        & $\sigma_X, \sigma_Y, \sigma_Z$ [m] & $[0.020, 0.030]$ & $0.25$ \\
        & $\sigma_{v_X}, \sigma_{v_Y}, \sigma_{v_Z}$ [mm/s] & $[0.18, 0.25]$ & $0.5$ \\
        \midrule
        \multirow{6}{*}{Constraints}
        & Position & \makecell{tangent\\half-spaces} & KOZ \\
        & KOZ radius $R$ [m] & -- & $12$, $20$ \\
        & $a_{\max}$ [mm/s$^2$] & $[2, 4]$ & $3$ \\
        & Risk $\varepsilon_x, \varepsilon_u$ & $[0.01, 0.1]$ & $0.05$ \\
        \bottomrule
    \end{tabular}
\end{table}

\subsubsection{Spacecraft inspection simulation}
The \(\amocs\) framework was applied to the test case of Table~\ref{tab:inspection_setup} for two values of the KOZ radius, namely, $R = 12$~m and $R = 20$~m.
The resulting control law was simulated using Basilisk \cite{kenneally_baslilisk_2020}, a high-fidelity astrodynamics simulation framework.
In addition to Keplerian orbital motion, Basilisk simulates perturbations such as gravitational harmonics, aerodynamic drag, and solar radiation pressure.
Given the short maneuver horizon and the close proximity of the two spacecraft, the HCW equations are expected to model the dynamics adequately, which is verified by the high-fidelity Basilisk simulations.

We simulated $100$ Monte-Carlo trajectories with initial conditions sampled from $\mathcal{N}(\mu_0, \Sigma_0)$.
The convex approximation~\eqref{eq:koz_halfspaces} of the KOZ constraints was refined four times, which took $118$~ms in total for \(\amocs\), including the initial solution.

We compare \(\amocs\) against two open-loop controllers that solve only the mean steering problem with the same cost and with deterministic constraints.
First, an \emph{uncertainty-unaware} controller that ignores the uncertainty, and second, an \emph{uncertainty-tube} controller that propagates the open-loop covariance $\Sigma_k$ and enlarges the KOZ radius to $R + 3\sqrt{\lambda_{\max}(\Sigma_k^{p})}$, where $\Sigma_k^{p}$ is the position block of $\Sigma_k$.
For both controllers, the chance constraints are replaced by deterministic constraints on the mean, i.e., the uncertainty-dependent tightening terms are dropped, and the KOZ is approximated by the half-spaces~\eqref{eq:koz_halfspaces}, with radius $R$ for the uncertainty-unaware controller and with the enlarged radius $R + 3\sqrt{\lambda_{\max}(\Sigma_k^{p})}$ for the uncertainty-tube controller.

\begin{figure*}[t]
    \centering
    \includegraphics[width=\textwidth]{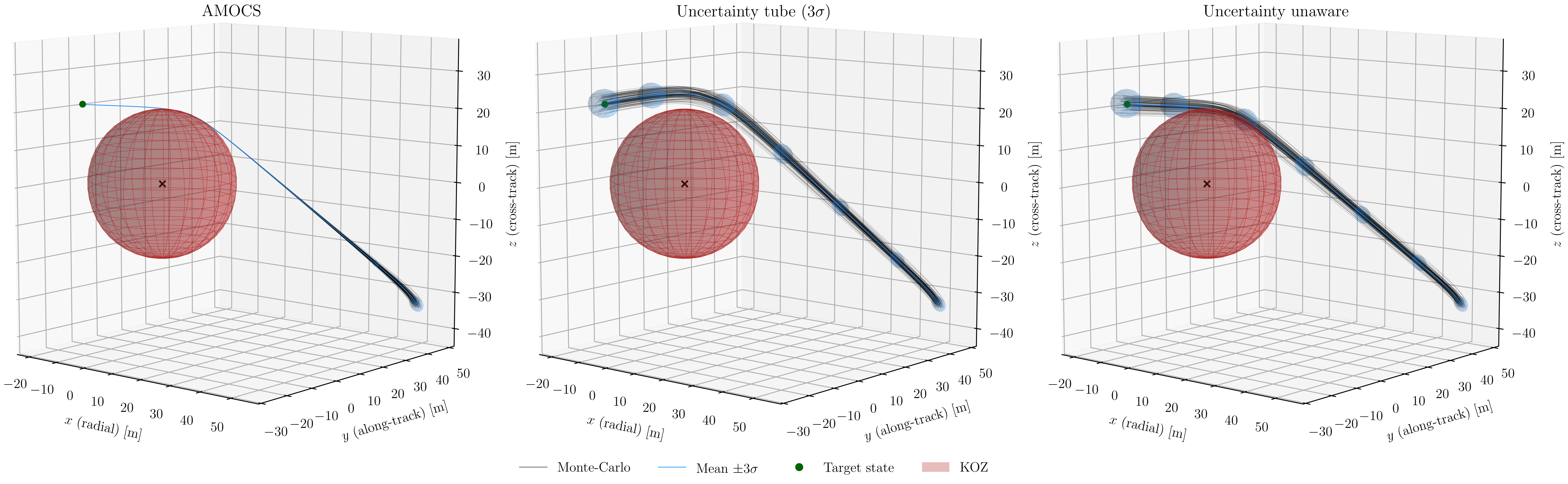}
    \caption{Spacecraft inspection - 3D inspector trajectories ($R = 20$~m).}
    \label{fig:basilisk_3d_trajectories}
\end{figure*}

\begin{figure}[ht]
    \centering
    \includegraphics[width=\columnwidth]{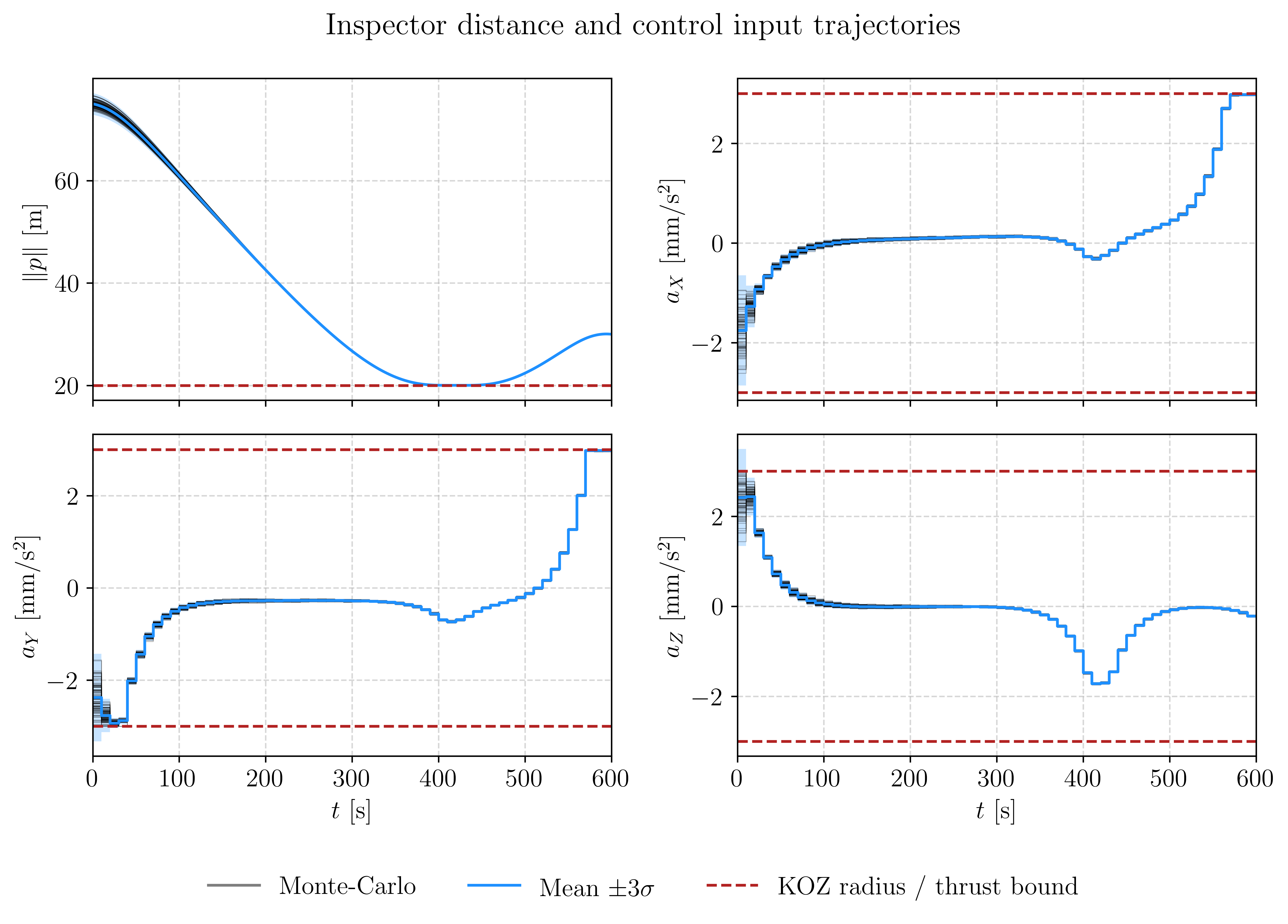}
    \caption{Spacecraft inspection - inter-satellite distance and control trajectories.}
    \label{fig:basilisk_distance_and_control_trajectories}
\end{figure}

Table~\ref{tab:basilisk_sim_results} shows the $\Delta V$ cost of the maneuver averaged over the Monte-Carlo simulations, and the empirical constraint violation metrics.
As in the quadrotor landing example, a constraint is considered to have been violated if its empirical violation probability exceeds the risk $\varepsilon_x$ or $\varepsilon_u$.
For $R = 20$~m, Figure~\ref{fig:basilisk_3d_trajectories} shows the inspector trajectories in the target's LVLH frame, and Figure~\ref{fig:basilisk_distance_and_control_trajectories} shows the inter-satellite distance and control trajectories.
As expected, the case with $R = 20$~m requires a greater $\Delta V$, yet both \(\amocs\) maneuvers satisfy all constraints, up to the finite-sample accuracy of the Monte-Carlo method.
The uncertainty-tube controller is more conservative, requiring a higher $\Delta V$, while the uncertainty-unaware controller violates the KOZ constraints.
Moreover, the empirical terminal covariance satisfied $\Sigma_N \preceq \Sigma_f$ without relying on the mixing layer (i.e., $\gamma = 1$).

\begin{figure}[ht]
    \centering
    \includegraphics[width=\columnwidth]{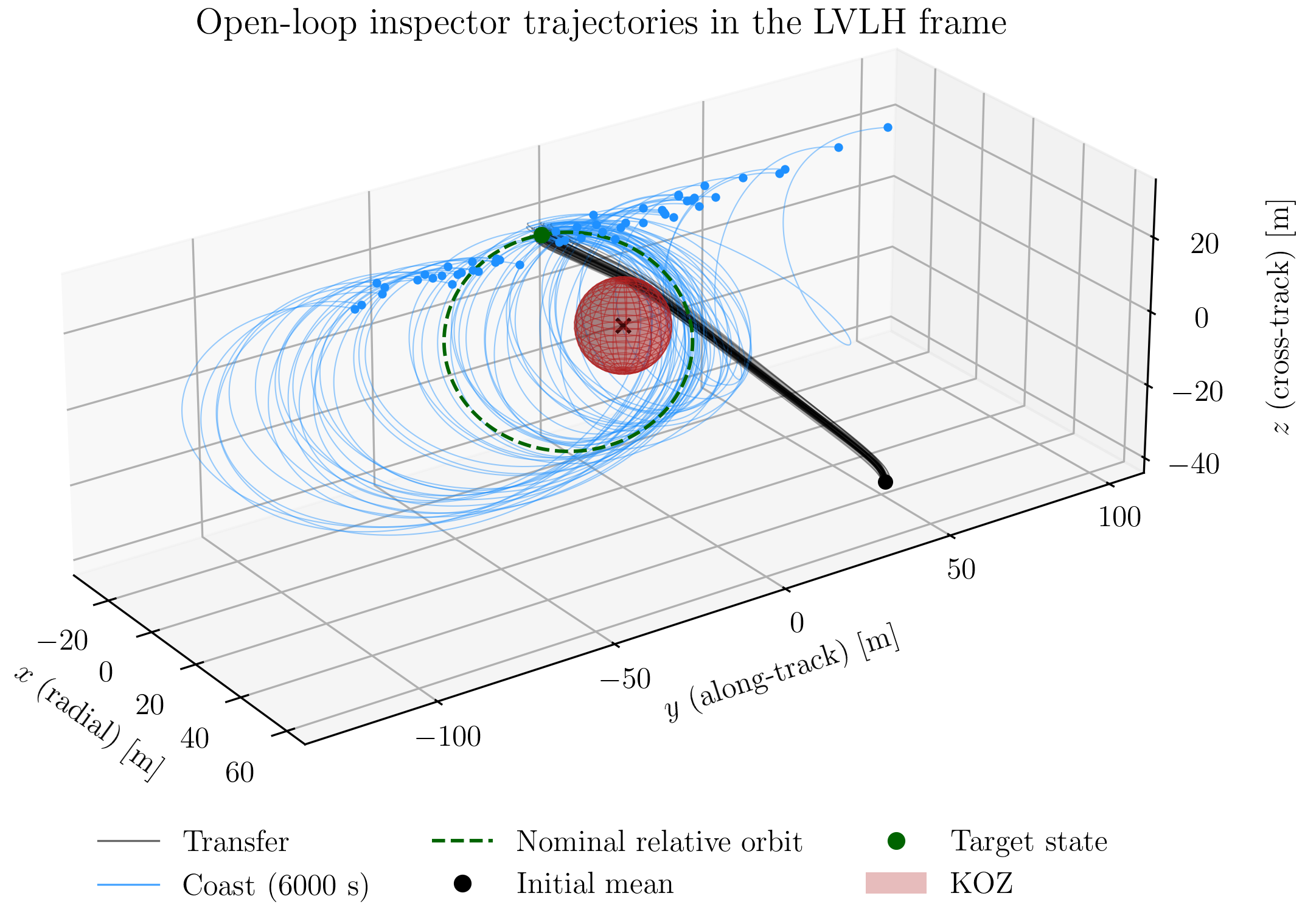}
    \caption{Dispersion of the spacecraft trajectories after the transfer maneuver.}
    \label{fig:basilisk_open_loop_dispersion}
\end{figure}

To further demonstrate the benefits of a covariance steering approach in this application, we simulated $50$ Monte-Carlo transfer trajectories under the uncertainty-unaware, open-loop controller, adding a $6,000$s-long coasting phase after the end of the transfer.
Without feedback, the dispersion of the initial state is not corrected during the transfer, and the state at the end of the transfer violates the drift-free condition $v_{Y} = -2nX$, which causes a secular along-track drift.
Figure~\ref{fig:basilisk_open_loop_dispersion} shows the resulting trajectories in the LVLH frame of the target.
The dashed green ellipse is the bounded relative motion which the inspector would follow after the transfer trajectory, if it reached $\mu_f$ exactly.

\begin{figure}[ht]
    \centering
    \includegraphics[width=1.0\columnwidth]{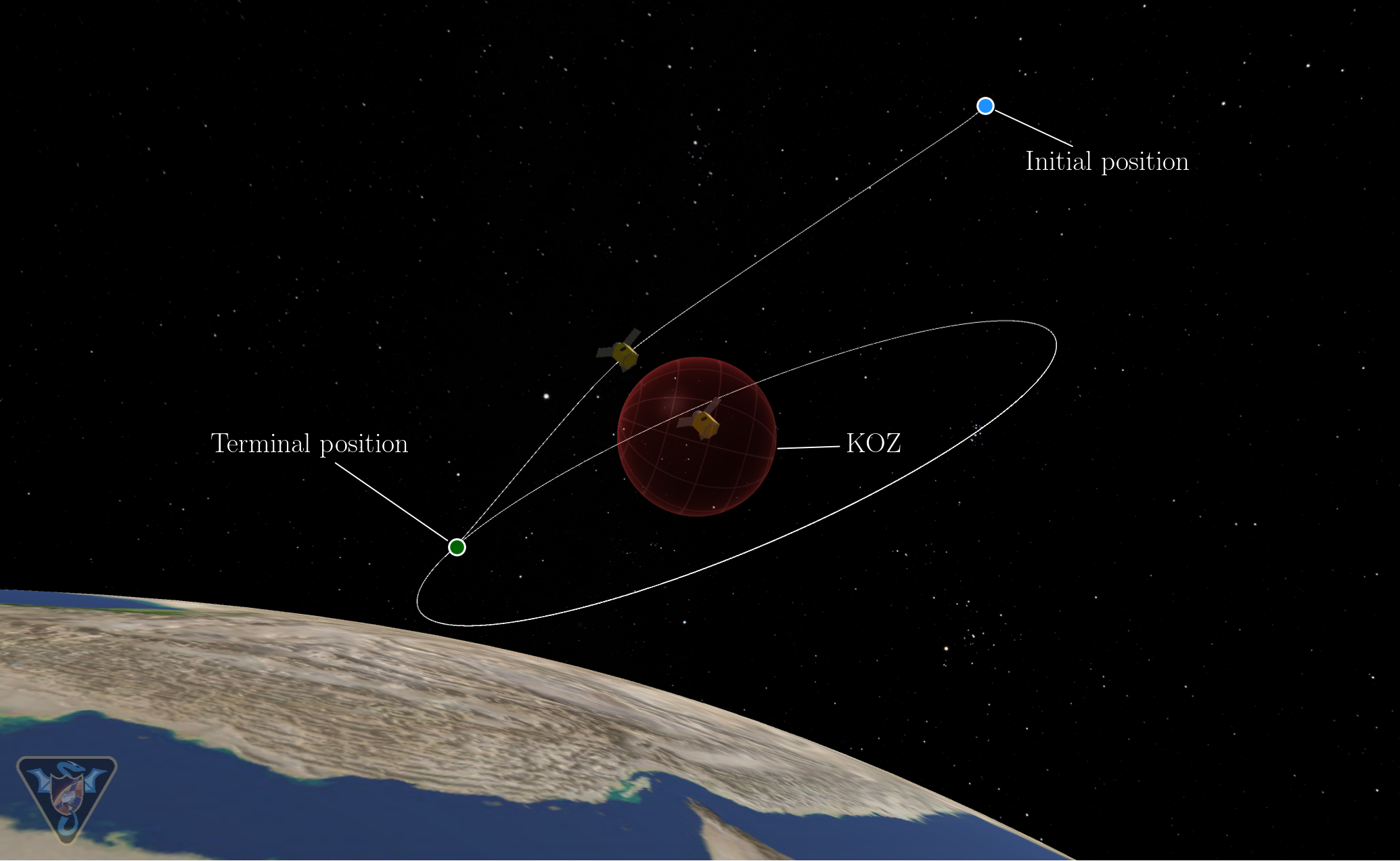}
    \caption{Spacecraft inspection maneuver visualization. The white line denotes the inspector trajectory in the target's LVLH frame. After the transient transfer trajectory, the inspector enters an elliptical bounded motion around the target.
    The complete animation can be found at 
  \url{https://youtu.be/8fMp3rKDOxc}.
    }
    \label{fig:vizard}
\end{figure}

Finally, Figure~\ref{fig:vizard} visualizes the transfer orbit of the inspector under the \(\amocs\) controller, as well as the resulting bounded relative motion after the inspector reaches the desired terminal state.
The visualization was created in Vizard \cite{wood2018flexible} and corresponds to one of the Monte-Carlo simulations.

\begin{table}[ht]
    \centering
    \caption{\(\amocs\), uncertainty-tube (Tube), and uncertainty-unaware (Unaware) controllers on the satellite inspection example.}
    \label{tab:basilisk_sim_results}
    \footnotesize
    \setlength{\tabcolsep}{1.5pt}
    \begin{tabular}{llcccccc}
        \toprule
        & & \multicolumn{3}{c}{$R=12$~m} & \multicolumn{3}{c}{$R=20$~m} \\
        \cmidrule(lr){3-5} \cmidrule(lr){6-8}
        & & \(\amocs\) & Tube & Unaware & \(\amocs\) & Tube & Unaware \\
        \midrule
        \multicolumn{2}{l}{\makecell[l]{Average $\Delta V$ [m/s]\\ $\Delta V = \sum_k \Vert a_k \Vert \Delta t$}} & $0.586$ & $0.613$ & $0.581$ & $0.660$ & $0.697$ & $0.656$ \\
        \midrule
        Violated & state (KOZ) & $0/59$ & $0/59$ & $8/59$ & $0/59$ & $0/59$ & $14/59$ \\
        constraints & input & $3/360$ & $0/360$ & $0/360$ & $3/360$ & $0/360$ & $0/360$ \\
        \bottomrule
    \end{tabular}
\end{table}

\section{Conclusions and Future Work}
This paper presented \(\amocs\), a framework based on amortized optimization for fast solution of discrete-time covariance steering problems under chance constraints.
A neural network predicts the policy's feedback gains, and two differentiable layers compute the mean-steering control inputs and enforce the terminal covariance constraint and the chance constraints.
Numerical examples on random linear systems, quadrotor landing, and spacecraft inspection demonstrated that the (CPU-based) \(\amocs\) framework performs similarly to recent state-of-the-art CS algorithms in terms of optimality, yet it requires orders-of-magnitude less computation time, even compared to GPU-based algorithms.

Interesting directions for future work include
extending the terminal covariance constraint from $\Sigma_N \preceq \Sigma_f$ to $\Sigma_N = \Sigma_f$ and enabling \(\amocs\) to handle time-varying dynamics to broaden the scope of potential applications.
%

\section*{Acknowledgment}

This work has been supported in part by NSF award 2551281.



\bibliographystyle{IEEEtran}
\bibliography{references}

\begin{IEEEbiographynophoto}{Dimitrios Moustroufis} is a Ph.D. student at the Daniel Guggenheim School of Aerospace Engineering, Georgia Institute of Technology, Atlanta, GA, USA. Previously, he was a controls and mission analysis engineer at the Libre Space Foundation. He obtained his integrated B.S. and M.S. Degree in Mechanical Engineering from the National Technical University of Athens, Greece, in July 2024. His research interests include stochastic optimal control, data-driven and learning-based control, and spacecraft guidance, navigation, and control.
\end{IEEEbiographynophoto}

\begin{IEEEbiographynophoto}{Siddhartha Ganguly} is an Assistant Professor in the Department of Artificial Intelligence at the Indian Institute of Technology Kharagpur, West Bengal, India. Previously, he was a postdoctoral researcher at the Daniel Guggenheim School of Aerospace Engineering, Georgia Institute of Technology, USA, and at the Department of Applied Mathematics and Physics, Graduate School of Informatics, Kyoto University, Japan. He received his doctoral degree from the Centre for Systems and Control at IIT Bombay, India, in September, 2024. His research interests include computational optimal transport, machine learning and AI, stochastic optimal control, and numerical methods for constrained optimal control and optimization.
\end{IEEEbiographynophoto}

\begin{IEEEbiographynophoto}{Panagiotis Tsiotras (Fellow, IEEE)} received the Ph.D. degree in aeronautics and astronautics from Purdue University, West Lafayette, IN, USA, in 1993. He is the David and Andrew Lewis Chair Professor with the Daniel Guggenheim School of Aerospace Engineering, Georgia Institute of Technology, Atlanta, GA, USA. His research interests include optimal control of nonlinear systems and ground, aerial, and space vehicle autonomy. Dr. Tsiotras has served on the Editorial Boards for the Transactions on Automatic Control, IEEE Control Systems Magazine, and the AIAA Journal of Guidance, Control and Dynamics. He was the recipient of the NSF CAREER award, the Outstanding Aerospace Engineer award from Purdue, and the IEEE Award for Technical Excellence in Aerospace Control. He is a Fellow of the American Institute of Aeronautics and Astronautics and the American Astronautical Society.
\end{IEEEbiographynophoto}

\end{document}